\documentclass[11pt]{article}
\usepackage[letterpaper,margin=1.0in]{geometry}
\usepackage{algorithm,algpseudocode,booktabs,comment}
\usepackage{mathtools}

\usepackage{amsmath,amsthm}
\usepackage[table]{xcolor}
\usepackage{array}
\usepackage{booktabs}
\usepackage{diagbox}
\usepackage{tikz}
\usetikzlibrary{arrows.meta,positioning}

\usepackage{amssymb}

\newcommand{\Description}[1]{}  

\definecolor{cSAME}{RGB}{200,230,201}
\definecolor{cDIFF}{RGB}{197,217,241}
\definecolor{cSTUCK}{RGB}{245,198,203}
\definecolor{cSPEC}{RGB}{255,224,178}

\newcolumntype{Y}{>{\centering\arraybackslash}p{0.95cm}}
\usepackage{graphicx}
\usepackage{makecell}
\usepackage{tabularx}
\usepackage{thmtools,thm-restate}

\usetikzlibrary{arrows.meta,shapes.geometric,positioning,fit,backgrounds}

\definecolor{cState}{RGB}{123,31,162}   
\definecolor{cCond}{RGB}{245,124,0}     
\definecolor{cAct}{RGB}{56,142,60}      
\definecolor{cA}{RGB}{56,142,60}        
\definecolor{cB}{RGB}{25,118,210}       
\definecolor{cX}{RGB}{211,47,47}        
\definecolor{cS}{RGB}{245,124,0}        

\usepackage{textcomp}
\usepackage{xcolor}
\usepackage{enumitem}
\usepackage{float}
\usepackage[font=scriptsize]{caption}
\usepackage{wrapfig}
\usepackage[labelformat=simple]{subcaption}

\usepackage{pgf,tikz,pgfplots}
\pgfplotsset{compat=1.15}
\usepackage{mathrsfs}
\usepackage{hyperref}
\usepackage{multicol}
\usepackage{multirow}

\usepackage{xcolor}
\usepackage[linesnumbered,ruled,vlined,algo2e]{algorithm2e}
\usepackage[export]{adjustbox}

\SetCommentSty{mycommfont}

\newtheorem{lemma}{Lemma}
\newtheorem{theorem}{Theorem}

\usepackage{balance} 

\title{
Online $k$-TRP and $k$-DARP on a Line:  Simplified and Improved} 

\author{
Bibek Maharjan\\
\small Kent State University\\
\small\texttt{bmaharj1@kent.edu}
\and
Gokarna Sharma\\
\small Kent State University\\
\small\texttt{gsharma2@kent.edu}
}
\date{}

\begin{document}

\maketitle

\begin{abstract}
 
Under a practically-motivated, scale-separation assumption on the input sequence, 
we present a  
simple scalable  algorithm for the  
fundamental online traveling repairperson problem on a line with  $k\geq 2s,s\geq 1,$ servers initially starting from a common depot. This algorithm achieves the same competitive ratio as in the state-of-the-art which uses a rather intricate approach.  
Restricting the release times to integers, we give an intuitive algorithm that obtains a better competitive ratio than the one achieved from the above approach when $k=4$. Finally, 
we present a scalable algorithm for the uncapacitated so-called online dial-a-ride problem on a line with $k\geq 2s,s\geq 1,$ servers, which is the first such result for the dial-a-ride problem. 
\end{abstract}


\section{Introduction}
\label{sec:Introduction}

The {\em Traveling Repairperson Problem} (TRP), also known as the minimum latency problem, is a fundamental routing problem in which a collection of servers must visit a set of requests so as to minimize the sum of their service completion times. Unlike the {\em Traveling Salesperson Problem}, where the objective is to minimize the maximum service completion time, the TRP places a premium on serving requests early. Consequently, an algorithm must balance the competing goals of reaching nearby requests quickly and making progress toward requests that are farther away. This tradeoff becomes particularly challenging in the {\em online} setting, where requests arrive over time and the algorithm must make routing decisions without knowing the future.
A  natural and well-studied extension of TRP is the so-called {\em Dial-A-Ride Problem} (DARP),   in which each request has a source (pickup) and a destination (delivery) and the goal is to transport a passenger between these two points. 
Therefore, TRP is a special case of DARP when source and destination points are the same. In DARP, a  request is complete only when its passenger reaches the delivery point.

In this paper, we study online TRP and DARP on a line with $k$ servers (repairpersons), all initially located at a common depot. Requests are specified by their release times and locations, and each server moves at (at most) unit speed. The objective is to minimize the sum of request completion times. 
Our goal is to design an online algorithm whose sum of completion times is bounded by a small multiple of the offline optimum, with a guarantee that improves as the number of servers increases.


The central challenge in online TRP  and DARP 
is that the servers must balance the service of currently known requests against the possibility that new requests will arrive while they are traveling. Committing to a route computed from the currently available requests may cause substantial delays for future arrivals. Conversely, repeatedly changing the route can prevent the servers from completing requests efficiently. Designing algorithms that balance these competing considerations is therefore a central issue in the competitive analysis of online TRP  and DARP 
\cite{BienkowskiKL21-ICALP,bonifaci2009-TCS,feuerstein2001line,Hwang}.

We denote online TRP and DARP on a line with the availability of $k$\footnote{For odd $k$, we set $s=\lfloor k/2\rfloor$. The one server is left unused and stays at the depot $o$ at all times.} $ \geq 2s$, $s\geq 1,$ servers by $k$-Line-TRP and $k$-Line-DARP, respectively. 
For $k$-Line-TRP, for any $k\geq 2s, s\geq 1$, 
the state-of-the-art randomized lower bound is $1+\frac{1}{2k-1}=1+\frac{1}{4s-1}$ \cite{fink2009new}  and upper bound is $z_s$\footnote{Unless we explicitly mention `randomized', the bound is deterministic.} \cite{bonifaci2009-TCS}, where $z_s$ is the unique real root greater than 1 of the equation $q^{s+1}-q^s-3q+1=0$. 
For $k$-Line-DARP, for any $k\geq 2$, the state-of-the-art lower bound is $3/2$ \cite{Bonifaci2006DARP} for any variant (capacitated/uncapacitated, preemptive/non-preemptive)  and the upper bound is 4 \cite{BienkowskiKL21-ICALP} for any variant and 3.877\footnote{We use throughout the paper the rounding of the non-integer competitive ratios to three decimal places.} \cite{Maharjan26} for the uncapacitated variant.
%
In this paper, we consider designing simple algorithms and 
start with the central difficulty in doing so. 

\vspace{2mm}
\noindent{\bf Pathological Near-Depot Regime and Practicality.} 
We denote by {\em near-depot regime} the requests released arbitrarily close to time zero with locations arbitrarily close to the depot. 
Such requests can have arbitrarily small offline completion times, creating a pathological near-depot behavior for an online algorithm, even when such requests represent only a small part of the overall workload. As a result, even a small 
delay incurred by an online algorithm may translate into a substantial multiplicative loss in its competitive ratio. 
Handling the near-depot regime requires an algorithm to coordinate its service decisions across arbitrarily fine spatial and temporal scales, often leading to intricate scheduling rules and delicate competitive analyses.  The state-of-the-art approach for $k$-Line-TRP due to \cite{bonifaci2009-TCS} handles the near-depot regime via an intricate scheduling rule. 

We argue that the near-depot regime is not representative of many practical routing and service systems. 
%
 In warehouse operations, pickup and delivery, and mobile service systems, requests often have a natural spatial or temporal separation from the depot. A request may be generated only after an order-processing stage, a task initiation event, or the placement of an item at an operational location. Likewise, operational locations may lie outside the immediate vicinity of the dispatch point. Thus, it is reasonable to investigate the algorithmic structure and performance in settings that isolates the pathological near-depot regime from the {\em operationally-relevant regime} 
 -- requests released after the initial time do not simultaneously have negligible release times and negligible distances from the depot. 
We show in this paper that we can design simple scheduled rules with simplified competitive analyses in the absence of the pathological near-depot regime.  

\vspace{2mm}
\noindent{\bf Isolating Near-Depot Regime.} We 
introduce the following {\em scale-separation} condition for TRP: 
\[
a_r> 0\Longrightarrow \max\{a_r,x_r\}\ge 1,
\tag{1}\]

where $a_r$ is release time for request $r$ and $x_r$ is $r$'s location measured from the depot. The scale-separation condition excludes only the requests from the near-depot regime but not from the operationally-relevant regime.
Requests released at time zero remain unrestricted -- any arbitrary number of requests may arrive at locations anywhere at time zero.
Although isolating the near-depot regime, the scale-separation condition  preserves the interaction between spatial uncertainty and release-time uncertainty that makes scheduling still challenging. 
We call the scale-separation in Equation 1 the {\em integer-scale-separation} if the non-zero release times are integers, i.e.,
\[a_r>0\Longrightarrow a_r\in \mathbb{Z}_{> 0}, \tag{2}\]
For DARP, 
the pathological near-depot behavior may also be triggered by requests released at time $0$. Therefore, we have the following scale-separation condition:   
\[a_r\geq  0\Longrightarrow \max\{a_r,p_r\}+|p_r-d_r|\ge 1.\tag{3}\]

We now discuss how scale-separation helps. It guaranties that for any TRP request $r$ with non-zero release time $a_r>0$, its optimal cost $C^*_r\geq \max\{a_r,x_r\}\geq 1.$ Likewise, for any DARP request $r$ with $a_r\geq 0$, the scale-separation condition guaranties the optimal cost $C^*_r\geq \max\{a_r,p_r\}+|p_r-d_r|\geq 1.$   We will argue later in this paper that this guarantee suffices for a simple scheduling rule for both TRP and DARP without worsening the competitive ratios. 

\vspace{2mm}
\noindent{\bf Positioning w.r.t. the Literature.} Our scale-separation condition can be positioned as a way to deal with the unrestricted power of the adversary 
-- create pathological behavior so as to make the competitive ratio either unbounded or large or demand a rather intricate algorithm design. 
The most closely related literature 
is due to Blom {\it et al.} \cite{blom2001online}, which introduced the so-called {\em fair adversary}: 
at any time $t$,  the server is within the convex hull of the depot and the locations of the requests released so far. They were able to design better competitive algorithms for online TSP against this adversary. Our scale-separation condition restricts the adversary in releasing requests arbitrarily close to time zero with locations arbitrarily close to the depot.  The distantly related literature is  \cite{AllulliABL08,GouleakisLS23,guragain2025temporal,GuragainS2026,JailletWagner2006} which restricts the power of the adversary via either time/space interval between consecutive requests or the request to be released up to some time in future or providing some prediction on time and/or locations the future requests will be released.  

\vspace{2mm}
\noindent{\bf Why Consider $k$-TRP and $k$-DARP on a Line Metric.} 
The line metric, which can represent a highway segment or a corridor, is a natural setting to investigate the fundamental effects of online uncertainty and multiple servers: the geometry is simple enough to permit precise competitive analysis, while the interaction among release times, travel distances, and the availability of multiple servers remains nontrivial.
The motivation to consider line also comes from the literature: 
$k$-TRP and $k$-DARP studies in an arbitrary metric have established bounds for any $k\geq 2$, independent of $k$, meaning that the competitive ratios do not scale with the increasing number of servers, see \cite{BienkowskiKL21-ICALP,bonifaci2009-TCS}. The line setting provides an opportunity to design scalable algorithms, and the ideas developed may in turn help to possibly design scalable algorithms in an arbitrary metric. 


\subsection{Contributions}
We show that isolating near-depot regime 
simplifies the rather involved approach used in \cite{bonifaci2009-TCS}: (i) some servers moving in modulated speeds (less than one) depending on the input sequence known so far, (ii) some servers waiting,  and (iii) some servers returning to the depot repeatedly and others not. 
In our approach, every server can move at unit speed at all times independently of the input sequence and each server can return to the depot repeatedly, simplifying  request serving and lifting the dependability of scheduling to the input sequence. 
For $k$-Line-TRP, we are able to establish the following theorem, matching the competitive ratio as in \cite{bonifaci2009-TCS}.   

\begin{theorem}
\label{theorem:k-Line-TRP}
For any $k=2s,s\geq 1$, 
     there is a simple $z_s$-competitive online algorithm for $k$-Line-TRP under the scale-separation assumption of Equation 1, where $z_s$ is the unique real root greater than 1 of the equation $q^{s+1}-q^s-3q+1=0$. ({\bf Section \ref{sec:k-Line-TRP}})
    \end{theorem}

Theorem \ref{theorem:k-Line-TRP} gives precisely $z_s\approx 2.170$ competitive ratio for 4-Line-TRP. 
We develop a simple algorithm that 
achieves the following theorem 
for $4$-Line-TRP. 

\begin{theorem}
\label{theorem:k-Line-TRP-Integer}
For $k=4(s=2)$, there is an intuitive $2.143$-competitive online algorithm for $k$-Line-TRP under the integer-scale-separation assumption of Equation 2. 
({\bf Section \ref{sec:4-Line-TRP}})
\end{theorem}

Unfortunately,  even under the integer-scale-separation assumption, 
we are not able to extend the phenomena of Theorem \ref{theorem:k-Line-TRP-Integer} to $2\leq k\leq 3$ and $k\geq 6$, i.e., we obtain the same bound as in Theorem \ref{theorem:k-Line-TRP} for $2\leq k\leq 3$ and we obtain the flat 2 for $k\geq 6$. 

Regarding $k$-Line-DARP, we consider its uncapacitated variant, which we denote by $k$-Line-U-DARP. We develop a simple algorithm inspired by our approach for $k$-Line-TRP (Theorem \ref{theorem:k-Line-TRP}) 
that achieves the following theorem under the scale-separation assumption in Equation 3.


\begin{theorem}
\label{theorem:k-Line-U-DARP}
    For any $k=2s,s\geq 1$, there is a simple $(4\cdot 2^{2/k}-1)$-competitive online algorithm for $k$-Line-U-DARP under the scale-separation assumption of Equation 3.  ({\bf Section \ref{sec:k-Line-U-DARP}})
    \end{theorem}

Theorem \ref{theorem:k-Line-U-DARP} is the first result for DARP in which the competitive ratio approaches $3$ with the increasing number of servers. 
The state-of-the-art is $3.877$ \cite{Maharjan26} for $k$-Line-U-DARP.

%

\subsection{Overview of the  Techniques} 
Let $k=2s,s\geq 1$. We discuss the TRP technique for a half-line using $s$ servers (the technique for the opposite half-line is analogous). 
The central idea is to construct a simple {\em staggered excursion schedule} for each server always moving at unit speed. 
Each excursion $E_n$ travels outward from the depot $o$ at start time $T_n$, reaches a prescribed radius $R_n$, and returns to $o$ at $T_n+2R_n$. Let $q>1$ be a geometric growth factor. The excursion radii $R_n$ of $E_n$ grows geometrically by a factor of $q$ relative to the preceding excursion $E_{n-1}$. 
Staggering allows the servers to cover different geometric scales at different times, creating a frequent sequence of opportunities for requests to be served.

\begin{table}[ht!]
\footnotesize
\begin{center}
\resizebox{\textwidth}{!}{
\begin{tabular}{|p{3.2cm}|c|c|c|c|c|c|c|c|c|c|c}
\hline
Regular excursion $E_n$ & $E_1$ & $E_2$ & $E_3$& $E_4$& $E_5$& $E_6$& $E_7$ & $E_8$ & $E_9$ & $E_{10}$ & $\ldots$\\
\hline
Start time $T_n$ & $q^{-4}$ & $q^{-3}$ & $q^{-2}$ & $q^{-1}$ & 1 & $q$ & $q^{2}$ & $q^{3}$ & $q^{4}$ & $q^{5}$ &$\ldots$\\
\hline
Radius $R_n$ & $Aq^{-4}$ & $Aq^{-3}$ & $Aq^{-2}$ & $Aq^{-1}$ & $A$ & $Aq$ & $Aq^{2}$ & $Aq^{3}$ & $Aq^{4}$ & $Aq^{5}$ & $\ldots$ \\
\hline
Return time $T_{n+s}$& $q$ & $q^{2}$ & $q^{3}$ & $q^{4}$ & $q^{5}$ & $q^6$ & $q^{7}$ & $q^{8}$ & $q^{9}$ & $q^{10}$ & $\ldots$\\
\hline
\end{tabular}
}
\end{center}
\vspace{-5mm}
\caption{An illustration of the staggered regular excursion schedule of the $s=5$ servers on a half-line (positive or negative) starting from and ending at the depot $o$. Here $q>1$, $A=\frac{q^s-1}{2}$, and $R_n=Aq^{n-s}$.} 
\label{table:excursions}
\end{table}

\begin{figure}[t] 
     \centering
         \includegraphics[width=\textwidth]{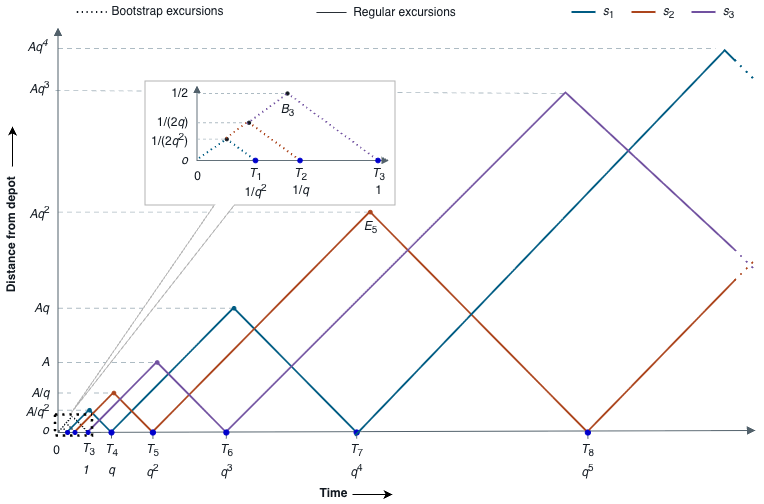}
   \vspace{-6mm}      
     \caption{An illustration of the bootstrap (dotted) and regular (solid) excursions for $s=3$ servers. Here $q>1$, $A=\frac{q^s-1}{2}$, and $T_i$ is the start time of  regular excursions $E_i$. All bootstrap excursions $B_i$ start from the depot at time $0$. 
}
     \label{fig:TRP-excursions}
     \vspace{-2mm}
\end{figure}

The excursions are indexed consecutively and assigned cyclically to the servers (see Table \ref{table:excursions} and Fig.~\ref{fig:TRP-excursions}). Each server executes every \(s\)-th excursion in the sequence, while the other excursions are performed by the remaining servers. The start time $T_n$ of excursion $E_n$ executed by server $s_i$ is chosen so that the duration of $E_n$ matches the interval between the start time $T_n$ of $E_n$ and the start time $T_{n+s}$ of the next excursion $E_{n+s}$ assigned to $s_i$. Consequently, $s_i$ returns to the depot precisely at $T_{n+s}$ when its next excursion $E_{n+s}$ is scheduled to begin. This structure permits the servers to operate independently while collectively implementing a staggered geometric  excursion schedule.

\begin{table}[ht!]
\footnotesize
\begin{center}
\resizebox{0.9\textwidth}{!}{
\begin{tabular}{|p{6.5cm}|c|c|c|c|c|}
\hline
Bootstrap excursion $B_n$ & $B_1$ & $B_2$ & $B_3$& $B_4$& $B_5$\\
\hline
Start time & 0 & 0 & 0 & 0 & 0 \\
\hline
Radius & $1/(2q^{4})$ & $1/(2 q^{3})$ & $1/(2 q^{2})$ & $1/(2 q)$ & $1/2$  \\
\hline
Return time (matches start time of $E1-E5$) & $1/q^{4}$ & $1/q^{3}$ & $1/q^{2}$ & $1/q$ & $1$ \\
\hline
\end{tabular}
}
\end{center}
\vspace{-5mm}
\caption{An illustration of the bootstrap excursions of the $s=5$ servers on a half-line (positive or negative) starting from and ending at the depot $o$, with $q>1$. 
$B_i$ for server $s_i$ finish just in time $T_i$ to start its first regular excursion $E_i$. } 
\label{table:bootstrap}
\end{table}

The schedule begins with a short bootstrap period (shown in Table \ref{table:bootstrap} and Fig.~\ref{fig:TRP-excursions}), 
during which the servers perform initial bootstrap excursions to establish coverage near $o$. These initial excursions handle the smallest-distance regime and ensure that the transition to the geometric schedule is well-defined.
Following the bootstrap period, the algorithm proceeds indefinitely according to the excursion sequence as discussed in the previous paragraph. 
In the bootstrap period, each server makes one excursion each. Their bootstrap excursions start simultaneously at time $0$. Let the $s$ servers be named $s_1,\ldots,s_s$. $s_i$ moves radius $\frac{1}{2q^{s-i}}$ and returns to $o$ at time $\frac{1}{q^{s-i}}$ which is its start time to transition to the geometric schedule. 

Whenever a request is released, the algorithm serves it at the first eligible outward traversal of an excursion that reaches its location after its release time. Since the schedule is fixed in advance, the service opportunities for each location are determined entirely by the geometric excursion sequence and the cyclic assignment of excursions to servers. A request may be missed by an excursion because the server visits its location before the request is released, in which case the algorithm relies on the next eligible excursion, i.e., our schedule is {\em request-independent}: the algorithm does not modify the excursion schedule in response to individual requests.  
This separation between the exploration schedule and request arrivals makes the algorithm simple and deterministic.  The geometric spacing of excursion start times ensures that the resulting (geometric) waiting time is bounded multiplicatively by the request's release time.  This allows its performance to be analyzed through the temporal and spatial structure of the excursions. Specifically, we use a {\em request-wise competitive analysis} that separates requests released at time zero from those released later. The bootstrap excursions ensure optimal service for requests sufficiently close to the depot, while the scale-separation condition provides a common lower bound on the offline completion times of positive-release requests. Together, these properties enable us to bound each request's completion time relative to its offline optimum and obtain a competitive guarantee 
by aggregating the individual bounds.


The competitive performance of the algorithm depends on the growth factor \(q\). A smaller $q$ provides more frequent excursions to nearby distances but causes the schedule to expand more slowly toward distant locations. Conversely, a larger $q$ reaches increasingly distant locations more rapidly but creates larger gaps between opportunities to serve requests at intermediate distances.
Therefore, $q$ is selected to balance these competing effects. Our analysis derives a competitive-ratio bound as a function of \(q\), and the algorithm uses the value minimizing this bound.

Collectively, these techniques are  what make the competitive analysis manageable:
\[
\underbrace{\text{spatial coverage}}_{\text{distance }{x_r}}
\quad+\quad
\underbrace{\text{geometric waiting}}_{\text{release time }{a_r}}
\quad\Longrightarrow\quad
\underbrace{\text{request-wise completion bound}}_{\text{relative to optimal $C^*_r$}}.
\]


For DARP, we adopt the same staggered geometric excursion schedule on both half-lines with some important modifications to guarantee the delivery of passengers for which pickup and delivery are on the opposite half-lines. We ask the earliest server on the half-line containing the pickup location to pickup and carry the passenger to the depot $o$ and {\em handover} it to the earliest server on the half-line containing the delivery location. We assume handovers  are instantaneous and a server does not need to wait for a handover -- at the same time the server carrying passenger reaches $o$, there is  a server from the opposite half-line reaching $o$ that can receive the handover. The growth factor $q$ we use here is much smaller compared to the one we used in TRP to guarantee that the DARP requests do not need to stay unserved for long (helping our competitive analysis).

\subsection{Related Work}
We first discuss $k$-TRP, $k=2s,s\geq 1$. The first study on online $k$-TRP  is by Bonifaci and Stougie
\cite{bonifaci2009-TCS}.
They established a randomized lower bound of $1+\frac{1}{2k}=1+\frac{1}{4s}$ and 
$z_s$-competitive guarantee for $k$-Line-TRP. 
In an arbitrary metric, they established the lower bound of $2$  and the upper bound of $(1+\sqrt{2})^2\approx 5.828$. 
In the Euclidean plane, they established the lower bound of $5/4$ for $k$-TRP with the upper bound the same as in the arbitrary metric. 
Fink {\it et al.} \cite{fink2009new} improved the 
$k$-Line-TRP randomized lower bound to $1+\frac{1}{2k-1}=1+\frac{1}{4s-1}$. Bienkowski {\it et al.} \cite{BienkowskiKL21-ICALP} improved the $k$-TRP competitive ratio to $4$ in the arbitrary metric. We improved it further to $3.877$ in \cite{Maharjan26}. 

We now discuss $k$-DARP. In the arbitrary metric, the best previously known lower bound is $2$ for any variant (capacitated/uncapacitated, preemptive/non-preemptive). The upper bound for any variant is 4 \cite{BienkowskiKL21-ICALP} which we improved to 3.877 \cite{Maharjan26} for the uncapacitated variant. For $k$-Line-DARP (any variant), the lower bound is $3/2$ \cite{Bonifaci2006DARP} and no upper bound is known in the literature.

As we discussed previously, there exists literature \cite{AllulliABL08,blom2001online, GouleakisLS23,guragain2025temporal,GuragainS2026,JailletWagner2006}  on ways to deal with the unrestricted power of the adversary so that the improved competitive ratio online algorithms could be designed. 
However, these works do not study TRP or DARP with the objective to minimize the sum of completion times. 
Finally, notice that the TRP bounds (previous and we develop) apply to TSP but the converse may not be true. Additionally, better bounds could be designed for TSP than the ones obtained using the TRP bounds.  


\section{Model and Preliminaries}
\label{sec:Model}
We give here model details and preliminaries we use in the $k$-Line-TRP and $4$-Line-TRP algorithms (Sections \ref{sec:k-Line-TRP} and \ref{sec:4-Line-TRP}).  Details specific to $k$-Line-U-DARP are given in Section \ref{sec:k-Line-U-DARP}. 

\vspace{2mm}
\noindent{\bf Model.}
We assume $k$ servers $s_1,\ldots, s_k$ positioned at the common depot  ($o$) at time $0$. Each server moves at (at most) unit speed. A finite set $\mathcal{R}$ of requests arrive over time. Each request $r\in \mathcal{R}$ is specified by a triple $r = (a_r, x_r,w_r)$, where $a_r \geq 0$ is its release time, $x_r\in \mathbb{R}$ is its location, and  $w_r > 0$ is its weight.
A request can be served only after its release. The {\em completion
time} $C_r$ of request $r$ is the first time at which a server visits $x_r$ at or after $a_r$, i.e., $C_r\geq a_r$. 
Service of a request is {\em instantaneous}.
We disregard requests released at $o$ at time $0$, since they can be served immediately at zero cost. If no positive-cost requests remain, the problem is trivial. 

\vspace{2mm}
\noindent{\bf Online and Offline Algorithm Costs.}
The objective is to minimize the {\em total weighted completion time}
$\mathrm{ALG}=\sum_{r\in \mathcal{R}}
w_rC_r$ by an online algorithm. 
We denote the cost of an optimal offline algorithm by 
$\mathrm{OPT}=\sum_{r\in \mathcal{R}}w_rC^*_r$, where $C^*_r$ is the completion time of request $r$ by an optimal offline algorithm. 
The offline servers have the same starting position and speed as the online servers but know the entire request sequence in $\mathcal{R}$ in advance. 
In this paper, we minimize the ratio $\mathrm{ALG}/\mathrm{OPT}$ via minimizing {\em request-wise competitive ratio} $C_r/C^*_r$ for each request $r\in \mathcal{R}$. 
An online algorithm has request-wise competitive ratio $\rho$ if $w_rC_r\leq \rho w_rC^*_r, \forall r\in \mathcal{R}.$ But for $\mathrm{ALG}/\mathrm{OPT}$ objective, we instead want $\sum_{r\in \mathcal{R}}w_rC_r\leq \alpha \sum_{r\in \mathcal{R}}w_rC^*_r$. Summing over the request-wise competitive ratios of all requests in $\mathcal{R}$ immediately gives 
$\sum_{r\in \mathcal{R}}w_rC_r\leq \rho \sum_{r\in \mathcal{R}}w_rC^*_r$. Therefore, $\alpha\leq \rho$. Also, since we minimize the request-wise competitive ratio, we can drop $w_r$ from  consideration as $w_r$ has no impact in our  competitive analysis ($w_r$ appears in both $C_r$ and $C^*_r$ and hence cancels out). 

\vspace{2mm}
\noindent{\bf Line Metric.} Let $\mathcal{W}\subseteq \mathbb{R}$ be a set of points on the real line. The metric  $d:\mathcal{W}\times \mathcal{W}\rightarrow \mathbb{R}_{\geq 0}$ is defined by $d(x,y)=|x-y|$ for every two distinct points $x,y\in \mathcal{W}$. The pair $(\mathcal{W},d)$ is called a line metric. 
We assume that depot $o\in \mathcal{W}$ and $o=0$. For a location $x$, we denote by $|x|=d(o,x)$ the distance from the depot $o$ to the location $x$. 
The {\em positive half-line} is the set $\mathbb{R}^+=\{x\in \mathcal{W}:x\geq 0\}$. 
The {\em negative half-line} is the set $\mathbb{R}^-=\{x\in \mathcal{W}:x\leq 0\}$. Notice that we include the depot $o$ in both $\mathbb{R}^+$ and $\mathbb{R}^-$ as we design half-line algorithms as the building blocks for the full-line algorithms.    

\vspace{2mm}
\noindent{\bf Excursion, Full and Partial Excursions.}
An {\em excursion} is a trajectory $p:[a,c]\rightarrow \mathbb{R}$ such that $p(a)=st$ and $p(c)=ed$, where $st$ and $ed$ are the designated start and endpoints. Additionally, $p$ is continuous and unit-speed, and it  may reverse direction. We call $c-a$ the {\em duration} of the excursion. We denote by {\em outward traversal} the duration of $p$ before it reverses direction. The duration of $p$ after reversal until the endpoint is called the {\em return traversal}.

A {\em full excursion} with starting time \(a\geq 0\) and radius \(R>0\) is an excursion that: (i) starts at $o$ at time \(a\), (ii) travels outward at unit speed to distance \(R\), (iii) reverses direction at distance \(R\), and (iv) returns to $o$ at time \(a+2R\). The full excursion duration is $2R$ and $o$ is revisited at time $a+2R$. 
Its position function is
\[
p_{a,R}(t)=
\begin{cases}
t-a, & a\leq t\leq a+R,\\
a+2R-t, & a+R<t\leq a+2R.
\end{cases}
\]
For every location $x\in [0,R]$, the server visits $x$ twice: $V_{a,R}(x)=a+x$ on the outward traversal, and $W_{a,R}(x)=a+2R-x$ on the return traversal.

A {\em partial excursion} is a modification to the full excursion such that the return endpoint is \(b\in[0,R)\) not $o$. The partial excursion duration is $2R-b$ and it ends at time
$a+2R-b.$
Its position function is
\[
p_{a,R,b}(t)=
\begin{cases}
t-a, & a\leq t\leq a+R,\\
a+2R-t, & a+R<t\leq a+2R-b.
\end{cases}
\]
The outward and return visit times are still
$V_{a,R}(x)=a+x$
and $W_{a,R}(x)=a+2R-x$,
provided \(b\leq x\leq R\). Locations \(x\in[0,b)\) are visited only on the outward traversal.
The partial excursions we use in Section \ref{sec:4-Line-TRP} may also have the starting point $a\in [0,R)$, not always $o$. 


\section{$k$-Line-TRP}
\label{sec:k-Line-TRP}
Given $k=2s,s\geq 1,$
we first develop a half-line algorithm with $s$ servers (the algorithm for the opposite half-line is analogous) and extend it to the full-line algorithm. 
The pseudocode is in Algorithm 1.
The algorithm uses the scale-separation condition of Equation 1.


\vspace{2mm}
\noindent\fbox{\begin{minipage}{\textwidth}
\label{box}
\noindent {\bf Algorithm 1: $Staggered\_Round\_Trips$ on a half-line}

\noindent ~~~~~{\bf Input:} number of servers \(s\ge 1\), parameter \(q>1\), $T_i=q^{i-s}, R_i=\frac{q^s-1}{2}T_i$.

\noindent ~~~~~{\bf For each} server \(s_i\), \(i=1,2,\ldots,s\):

\noindent ~~~~~~~~~~1.  At time \(0\), travel a bootstrap excursion of radius \(T_i/2\) from $o$ and then return  to $o$. 

\noindent ~~~~~~~~~~2.  At time \(T_i\), begin a regular excursion of radius \(R_i\). 

\noindent ~~~~~~~~~~3. After completing regular radius \(R_i\)-excursion, immediately start another  of radius \(q^sR_i\).


\end{minipage}}
\vspace{2mm}

Algorithm 1 uses a geometric parameter $q>1$, which controls the rate at which its coverage radius grows.
It constructs a predetermined sequence of excursions $E_1,E_2,\ldots$, which we call {\em regular excursions}.  The regular excursions are preceded by short excursions to provide initial coverage near the depot, which we call {\em bootstrap excursions}. We discuss them separately below (illustrated in Fig.~\ref{fig:TRP-excursions}).

\vspace{2mm}
\noindent{\bf Regular Excursions (Lines 2 and 3 in Algorithm 1).}
Each regular $E_n$ starts at the depot $o$, travels outward along the half-line, reaches the maximum radius $R_n$, and returns to $o$. The start times and radii are defined by $T_n=q^{n-s}$ and $R_n=\frac{q^s-1}{2}T_n.$
Thus, each regular excursion grows geometrically at scale: $T_{n+1}=qT_n$ and $R_{n+1}=qR_n.$ The return time of excursion $E_n$ is $T_n+2R_n=T_n+(q^s-1)T_n=q^sT_n=T_{n+s}$. Consequently, each regular excursion lasts exactly $s$ geometric time periods. 
The regular excursions are assigned cyclically to the $s$ servers as follows: 
\begin{itemize}
    \item $E_1,E_{s+1},E_{2s+1}, \ldots$ are assigned to server $s_1$,
    \item  $E_2,E_{s+2},E_{2s+2}, \ldots$ are assigned to server $s_2$,
    \item and so forth.
\end{itemize}

Because excursion \(E_n\) returns at \(T_{n+s}\), the same server becomes available exactly when its next assigned excursion begins. Thus, the schedule is physically feasible without requiring any server to overlap its own excursions. The staggering is important: it makes the  algorithm to interleave the excursions of the servers to obtain more frequent opportunities for serving requests. Consider the excursions $E_1,\ldots,E_s$ which are the first regular excursions for server $s_1,\ldots,s_s$, respectively. These excursions start at different times since the bootstrap excursions (discussed later) preceding these finish at different times. This is is contrast to bootstrap excursions, which start at the same time $0$ for all the servers (but finish at different times). 

For a request \(r=(a_r,x_r,w_r)\), the algorithm serves it at the first outward traversal of location \(x_r\) occurring at or after its release time.
During excursion \(E_n\), the outward traversal visits \(x\in[0,R_n]\) at time
$T_n+x.$
Therefore, if the request is not served by an earlier eligible excursion, it is served at the first excursion \(E_n\) satisfying
$R_n\ge x_r$ and $
T_n+x_r\ge a_r.$
Its completion time is thus
\[
C_r=\min_{\substack{n\ge 1,R_n\ge x_r,T_n+x_r\ge a_r}}
(T_n+x_r),
\]
subject to the initialization convention for the initial excursions. Algorithm 1 never delays a request once an eligible outward traversal reaches it; it simply uses the next scheduled opportunity.

\vspace{2mm}
\noindent{\bf Bootstrap Excursions (Line 1 in Algorithm 1).} The bootstrap excursions help servers begin their regular excursions with appropriate initial positions and availability times. They cover the small-radius region while the regular excursions establish the larger-scale service pattern.  Every server starts its  bootstrap excursion at time $0$ in unit speed.  Formally, Let $T_i$ be the start time of the first regular excursion $E_i$ of server $s_i$. During bootstrap excursion $B_i$, server $s_i$ moves from $o$ to $T_{i}/2$, and then returns to $o$. Since it starts at time $0$ and moves in unit speed, it completes $B_i$ at time $T_{i}$ and hence ready to start regular excursion $E_i$ at time $T_i$.  In particular, the initial excursion $B_s$ of $s_s$ reaches distance $T_{s}/2=1/2$ and returns to $o$ at $T_s=1$. Notice also that each server $s_i$ runs a single $B_i$ and then moves to running $E_i$. 
The bootstrap excursions facilitate initialization; the main competitive analysis focuses on the regular (geometrically expanding) excursions.

Each server follows its prescribed trajectory independently of the requests. Whenever a server visits the location of an unserved request after its release, it is served immediately.
If multiple server can serve a request at the same earliest time, any one of them can be its server.

\vspace{2mm}
\noindent{\bf Full-line Algorithm.} We now discuss how Algorithm 1 can be extended to the full-line algorithm. The pseudocode is given in Algorithm 2. Having $k=2s,s\geq 1,$ servers, the idea is to run Algorithm 1 on both half-lines with $s$ servers on each side. The servers assigned to one side stay at that side running the excursions (bootstrap and regular) as prescribed in Algorithm 1. The parameters are stored and manipulated on each half-line without interference to the opposite half-line. 

\vspace{2mm}
\noindent\fbox{\begin{minipage}{\textwidth}
\label{box}
\noindent{\bf Algorithm 2: $Full\_Line$}

\noindent ~~~~~{\bf Input:} number of servers \(k=2s, s\ge 1\)

\noindent ~~~~~Assign servers $s_1,\ldots s_s$ to the negative half-line and $s_{s+1},\ldots,s_k$ to the positive half-line.

\noindent ~~~~~On each half-line, each assigned server $s_i$ runs Algorithm 1:  $Staggered\_Round\_Trips$.







\end{minipage}}

\subsection{Analysis of the Algorithms}
We first analyze Algorithm 1 and establish the correctness and competitive ratio guarantees with $s\geq 1$ servers. We will then analyze Algorithm 2 for the same with $k=2s,s\geq 1,$ servers.

\begin{lemma}

Algorithm 1 defines feasible unit-speed trajectories for all $s\geq 1$ servers, with every server starting at $o$ at time 0 and returning to $o$ at the end of each excursion.
\end{lemma}

\begin{proof}
For server $s_i$, the initial bootstrap excursion $B_i$ has length
$2\cdot\frac{T_{i}}2=T_{i}$,
and therefore finishes at time $T_{i}$.
Its first regular excursion $E_i$ starts at precisely $T_i$. More generally, if $s_i$ performs the excursion $E_n$, it returns to $o$ at time $T_{n+s}$. Its next excursion is $E_{n+s}$ and starts at exactly at $T_{n+s}$. The length of each regular excursion $E_n$ is equal to the time available for completing it:
$
2R_n=T_{n+s}-T_n.
$
Thus, no server needs to exceed unit speed, and consecutive excursions are compatible. 
\end{proof}

For any location $x\geq 0$, define the first regular excursion index whose outward portion reaches $x$: $n_0(x)=\min\{n\geq1:R_n\geq x\}$.
This index exists because $R_n$ increases without bound.
On the outward portion of excursion $E_n$, the server visits location $x\leq R_n$ at time $V_n(x)=T_n+x$. We do not use $w_r$ in competitive analysis as it has no impact.
\begin{lemma}
\label{lemma:nox}
If index $n_0(x)\geq2$, then
$T_{n_0(x)}
<
\frac{2q}{q^s-1}x.
$
\end{lemma}

\begin{proof}
Write $n_0=n_0(x)$. By the minimality of $n_0$,
$R_{n_0-1}<x\leq R_{n_0}.$
Since $R_n=AT_n, A=\frac{q^s-1}{2},$ and $T_{n_0}=qT_{n_0-1}$, we obtain
$T_{n_0}
=qT_{n_0-1}
<\frac{q}{A}x
=\frac{2q}{q^s-1}x.$
\end{proof}

\begin{lemma}
\label{lemma:012}
    Every location $x\in[0,1/2]$ is visited by server $s_s$ at time $x$ during its bootstrap excursion.
\end{lemma}

\begin{proof}
    The bootstrap excursion $B_s$ of $s_s$ moves outward from $o$ at time zero at unit speed until reaching $1/2$. Hence it visits every $x\in[0,1/2]$ at time $x$. 
\end{proof}

\begin{lemma}
\label{lemma:ar0}
    For every request $r=(0,x_r,w_r)$,
\(
C_r
\leq
\max\{
1+2q^{1-s},
1+\frac{2q}{q^s-1}
\} C^*_r.
\)
\end{lemma}
\begin{proof}

If $x_r=0$, the request $r$ is served at time zero. If $0<x_r\leq1/2$, Lemma \ref{lemma:012} shows that it is served at time $x_r$. In either case,
\(
C_r=x_r.
\)
Now suppose $x_r>1/2$, and let $n_0=n_0(x_r)$. The outward portion of regular excursion $E_{n_0}$ visits $x_r$ at time $T_{n_0}+x_r$. Thus,
$C_r\leq T_{n_0}+x_r.
$

There are two cases.
\begin{itemize}
    \item {\bf Case 1: $n_0=1$.}
Since $T_1=q^{1-s}$ and $x_r>1/2$,
$T_1<2q^{1-s}x_r.$
It follows that
$C_r
<
(1+2q^{1-s})x_r.$

\item {\bf Case 2: $n_0\geq2$.}
By Lemma \ref{lemma:nox},
$T_{n_0}<\frac{2q}{q^s-1}x.
$
Therefore,
$
C_r
<
\left(1+\frac{2q}{q^k-1}\right)x_r.
$
\end{itemize}
Combining the above bounds and using
$C^*_r\geq x_r
$
gives the desired bound.
\end{proof}

\begin{lemma}
\label{lemma:arge0}
   For every request $r=(a_r,x_r,w_r)$ with $a_r>0$ satisfying Equation 1,
$C_r
\leq
\max\{
q,
1+q^{1-s},
1+\frac{2q}{q^s-1}
\}C^*_r.
$
\end{lemma}
\begin{proof}
By Equation 1,
$L:=\max\{a_r,x_r\}\geq1.$
Therefore, $C^*_r\geq L$.

Let $n_0=n_0(x_r)$. We distinguish two cases according to the relative sizes of $a_r$ and $x_r$.

\begin{itemize}
    \item 
{\bf Case $a_r<x_r
$.}
The outward portion of excursion $n_0$ reaches $x_r$ at time $T_{n_0}+x_r$, which is strictly greater than $a_r$. Hence,
$C_r\leq T_{n_0}+x_r.
$

If $n_0=1$, then $T_1=q^{1-s}$ and $x_r=L\geq1$. Consequently,
$C_r
\leq x_r+q^{1-s}
\leq (1+q^{1-s})L.
$

If $n_0\geq2$, Lemma \ref{lemma:nox} yields
$C_r
<
\left(1+\frac{2q}{q^s-1}\right)x_r
\leq
\left(1+\frac{2q}{q^s-1}\right)L.
$

\item {\bf Case $a_r\geq x_r$.}
Here $L=a_r\geq1$.
First suppose that
$T_{n_0}+x_r\geq a_r.$
The outward portion of excursion $n_0$ visits $x_r$ after release, so
$C_r\leq T_{n_0}+x_r.$

If $n_0=1$, then
$C_r
\leq q^{1-s}+x_r
\leq q^{1-s}+a_r
\leq (1+q^{1-s})a_r\leq (1+q^{1-s})L.
$
If $n_0\geq2$, Lemma 
\ref{lemma:nox} gives
$C_r
<
\left(1+\frac{2q}{q^s-1}\right)x_r
\leq
\left(1+\frac{2q}{q^s-1}\right)a_r\leq \left(1+\frac{2q}{q^s-1}\right)L.
$

It remains to consider the case
$T_{n_0}+x_r<a_r.$
Choose the smallest integer $n>n_0$ such that
$T_n+x_r\geq a_r.$
Such an index exists because $T_n$ tends to infinity. By its minimality,
$T_{n-1}+x_r<a_r.$
Using $T_n=qT_{n-1}$, we obtain
$T_n<q(a_r-x_r).$
Moreover, $n>n_0$ implies $R_n\geq R_{n_0}\geq x_r$. Thus excursion $n$ reaches $x_r$, and its outward visit occurs after the release time $a_r$. Therefore,
$$C_r
\leq T_n+x_r\
<q(a_r-x_r)+x_r\
=qa_r-(q-1)x_r\
\leq qa_r \leq qL.
$$
\end{itemize}
The lemma follows.
\end{proof}

\begin{theorem}
\label{theorem:k-Line-TRP-s}
For every integer $s\geq 1$ and every $q>1$, Algorithm 1 is
$
\max\{
q,
1+2q^{1-s},
1+\frac{2q}{q^s-1}
\}
$-competitive on a half-line, on every finite request sequence $\mathcal{R}$ satisfying
Equation 1.
\end{theorem}
\begin{proof}
Consider any request $r=(a_r,x_r)$.
If $a_r=0$, Lemma \ref{lemma:ar0} gives
$C_r
\leq \max\{
1+2q^{1-s},
1+\frac{2q}{q^s-1}
\} C^*_r.$
If $a_r>0$, Lemma \ref{lemma:arge0} gives
$C_r
\leq \max\{
q,
1+q^{1-s},
1+\frac{2q}{q^s-1}
\}C^*_r.$
Combining these bounds,  for every request $r$,
$C_r
\leq \max\{
q,
1+2q^{1-s},
1+\frac{2q}{q^s-1}
\}C^*_r.$
Summing over all requests in $\mathcal{R}$ yields
$$\mathrm{ALG}=\sum_{r\in \mathcal{R}} C_r
\leq
\max\{
q,
1+2q^{1-s},
1+\frac{2q}{q^s-1}
\}\sum_{r\in \mathcal{R}} C^*_r
=\max\{
q,
1+2q^{1-s},
1+\frac{2q}{q^s-1}
\}\mathrm{OPT}.$$
\end{proof}

We now choose $q$ to minimize the upper bound in Theorem \ref{theorem:k-Line-TRP-s}. The two principle terms are $q$ and $1+\frac{2q}{q^s-1}.$ Balancing them gives $q=1+\frac{2q}{q^s-1}$ or equivalently $q^s(q-1)=3q-1$. Let $z_s>1$ denote the unique solution to $q^s(q-1)=3q-1$.
We have the following lemma.
\begin{lemma}
\label{lemma:zs}
    for every $s\geq 2$, $1+2z_s^{1-s}\leq z_s$. 
\end{lemma}
\begin{proof}
  Since $z_s$ is the solution to $q^s(q-1)=3q-1$, it gives $z_s^s(z_s-1)=3z_s-1$. Dividing by $z_s^s$ gives $z_s-1=\frac{3z_s-1}{z^s_s}.$ Therefore, $z^{1-s}_s=\frac{z_s(z_s-1)}{3z_s-1}.$ It follows that  $2z^{1-s}_s=\frac{2z_s(z_s-1)}{3z_s-1}.$ Since $z_s>1$, $\frac{2z_s}{3z_s-1}<1$. Consequently, $2z^{1-s}_s<z_s-1.$
\end{proof}

\begin{theorem}
\label{theorem:qzs}
      Let \(s\ge2\), and let \(z_s>1\) be the unique solution of
$z_s^s(z_s-1)=3z_s-1.$
Then Algorithm 1 with \(q=z_s\) is \(z_s\)-competitive for $s$-Line-TRP on a half-line, for every finite request sequence $\mathcal{R}$ satisfying Equation 1. For $s=1$, Algorithm 1 is $2+\sqrt{3}\approx 3.732$-competitive.
\end{theorem}
\begin{proof}
By Theorem \ref{theorem:k-Line-TRP-s},
$C_r\leq \max\left\{
z_s,\,
1+2z_s^{1-s},\,
1+\frac{2z_s}{z_s^s-1}
\right\}C^*_r.$
Since we are balancing the principle terms $
1+\frac{2z_s}{z_s^s-1}
=
z_s.
$
By Lemma \ref{lemma:zs},
$1+2z_s^{1-s}\le z_s,
$ for $s\geq 2$.
Therefore,
$\max\left\{
z_s,\,
1+2z_s^{1-s},\,
1+\frac{2z_s}{z_s^s-1}
\right\}=z_s.$
The competitive bound follows from Theorem \ref{theorem:k-Line-TRP-s}.

We now consider the case of $s=1$. For $s=1$, we have that $1+2q^{1-s}=1+2q^0=3$. Therefore, we obtain $\max\{
q,
1+2q^{1-s},
1+\frac{2q}{q^s-1}
\}=\max\{
q,
3,
1+\frac{2q}{q-1}
\}$ from Theorem \ref{theorem:k-Line-TRP-s}.
The two competing terms are $q$ and $1+\frac{2q}{q-1}$. We balance them: $q=1+\frac{2q}{q-1},$ which gives $q^2-4q+1=0.$ The solution to this equation satisfying $q>1$ is $q=2+\sqrt{3}\approx 3.732.$ The 
term 3 is dominated by the solution $q$ and hence Algorithm 1 is $(2+\sqrt{3})$-competitive with $s=1$ on a half-line for request sequences $\mathcal{R}$ satisfying Equation 1.  
\end{proof}


\noindent{\bf Proof of Theorem \ref{theorem:k-Line-TRP}.}
\begin{proof}
  Consider Algorithm 2 with $k=2s,s\geq 1,$ servers, assigning $s$ servers to the negative half-line and  $s$ servers to the positive half-line. Theorem \ref{theorem:qzs} establishes the $q=z_s$ competitive ratio for Algorithm 1 on a half-line, i.e., for reach request $r$ in that half-line, $C_r\leq q C^*_r$. Repeating the same analysis on the opposite half-line,   for reach request $r'$ in that half-line, $C_{r'}\leq q C^*_{r'}$. 
  Let $\mathcal{R}^-$ be the requests in the set $\mathcal{R}$ that arrive on a half-line (excluding the depot). Let $\mathcal{R}^+$ be the requests in the set $\mathcal{R}$ that arrive on the opposite half-line (including the depot). We have that $\mathcal{R}=\mathcal{R}^-\cup \mathcal{R}^+$ and $\mathcal{R}^-\cap \mathcal{R}^+=\emptyset$. Since full-line problem is separately into two independent half-line problems and servers never need to cross the depot to serve requests on the opposite side, 
  $$\mathrm{ALG}=\sum_{r\in \mathcal{R}^-}C_r+\sum_{r'\in \mathcal{R}^+}C_{r'}, \mathrm{OPT}=\sum_{r\in \mathcal{R}^-}C^*_r+\sum_{r'\in \mathcal{R}^+}C^*_{r'}.$$
  We are intentionally not using $w_r$ as it has no impact in our request-wise competitive analysis. We have from Theorem \ref{theorem:qzs}, $$\sum_{r\in \mathcal{R}^-}C_r \leq q \sum_{r\in \mathcal{R}^-}C^*_r, \sum_{r\in \mathcal{R}^+}C_r \leq q \sum_{r\in \mathcal{R}^+}C^*_r,$$ where $q=2+\sqrt{3}$ for $s=1$ and the unique positive root $>1$ of equation $q^{s+1}-q^s-3q+1=0$ for $s\geq 2$. 
  Therefore,
   $$\mathrm{ALG}=q \sum_{r\in \mathcal{R}^-}C^*_r+ q \sum_{r'\in \mathcal{R}^+}C^*_{r'}= q\left(\sum_{r\in \mathcal{R}^-}C^*_r+\sum_{r'\in \mathcal{R}^+}C^*_{r'}\right)=q \cdot \mathrm{OPT}.$$
   The theorem follows for $k$-Line-TRP for $k=2s,s\geq 1$ servers.
\end{proof}

\section{4-Line-TRP} 
\label{sec:4-Line-TRP}
For $4$-Line-TRP, Theorem \ref{theorem:k-Line-TRP} gives competitive ratio $z_2\approx 2.170$. Here we develop a different approach that improves the competitive ratio to 2.143 for $4$-Line-TRP, under the integer-scale-separation condition in Equation 2. 
%
As in Section \ref{sec:k-Line-TRP}, 
we first design a 2-Line-TRP algorithm on a half-line with 2.143 competitive ratio. We will then extend it to full line as in Algorithm 2 to obtain the  2.143 competitive ratio for the full line using 2 servers, which we denote by $s_1$ and $s_2$. 
Server $s_1$ works in full excursions whereas $s_2$ works in partial excursions (with starting point except the first partial excursion is not $o$). The pseudocode is in Algorithm 3 for $s_1$ and Algorithm 4 for $s_2$. 
Both the servers travel at unit-speed at all times, starting from time $0$.   

\vspace{2mm}
\noindent\fbox{\begin{minipage}{\textwidth}
\label{box}
\noindent{\bf Algorithm 3: $Full\_Excursions$ for server $s_1$ on a half-line}

\noindent ~~~~~{\bf Input:} parameters $\alpha,\beta$ with $\alpha+\beta=1, \beta>1/2$

\noindent ~~~~~{\bf For} $j=1,2:$

\noindent ~~~~~~~~Full excursion $FE_j$ starts at $o$, travels outward to  $\beta$, and returns to $o$.

\noindent ~~~~~{\bf For} $j\geq 3:$ 


\noindent ~~~~~~~~Full excursion $FE_j$ starts from $o$ at $2R_j, R_j=\beta2^{j-2}$, travels outward to $R_j$, and returns to $o$.

\end{minipage}}

\noindent\fbox{\begin{minipage}{\textwidth}
\label{box}
\noindent{\bf Algorithm 4: $Partial\_Excursions$ for server $s_2$ on a half-line}

\noindent ~~~~~{\bf Input:} parameters $\alpha,\beta$ with $\alpha+\beta=1, \beta>1/2$

\noindent ~~~~~{\bf For} $j=1,2,\ldots:$ 

\noindent ~~~~~~~~Let $R_j=2^{j-1},$ $S_j=(1-\alpha)R_j=\beta R_j$.

\noindent ~~~~~~~~Partial excursion $PE_j$ starts at $S_{j-1}$ ($S_0=0$), travels outward to $R_j,$ and returns to $S_j$.

\end{minipage}}
\vspace{2mm}

\begin{figure}[t] 
     \centering
         \includegraphics[width=\textwidth]{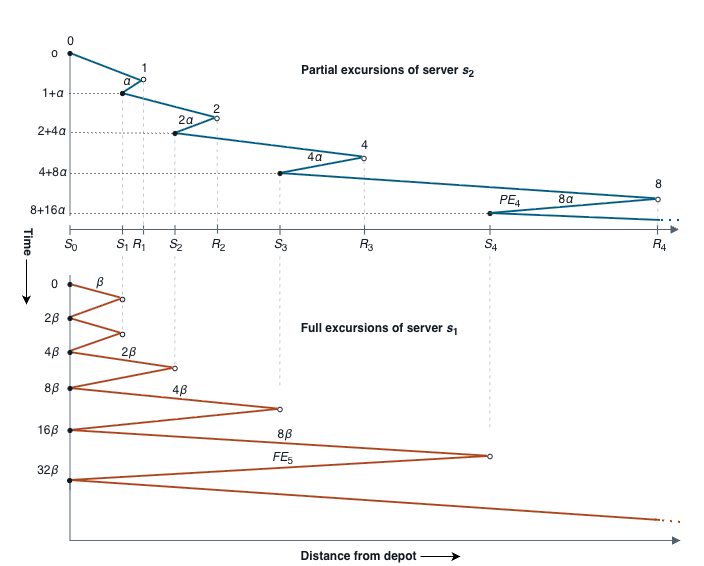}
   \vspace{-6mm}      
     \caption{An illustration of the partial excursions (blue) of the server $s_2$ and the full excursions (orange-red) of the server $s_1 $. We have that $\alpha+\beta+1$ with $\beta>1/2,\alpha>0$. $PE_4$ denotes a partial excursion that starts from $S_3$ reaches $R_4$ and returns to $S_4$. $FE_5$ denotes a full excursion that starts from the depot at time $16\beta$ and returns to the depot at time $32\beta$.  
}
     \label{fig:full-partial}
     \vspace{-2mm}
\end{figure}

The main idea is to use two complementary server trajectories: one server provides frequent service to nearby requests (which is $s_1)$, while the other explores progressively more distant regions (which is $s_2$). The design uses two parameters $\alpha>0,\beta>1/2$, satisfying
$\alpha+\beta=1.$ 
\begin{itemize}
\item {\bf Server $s_1$ is for inner-region coverage.} $s_1$ makes repeated full excursions from $o$. Its role is to provide relatively frequent opportunities to serve requests close to $o$. (Fig.~\ref{fig:full-partial})
\item {\bf Server $s_2$ is for outer-region coverage.} $s_2$  performs longer partial excursions through progressively more distant intervals. It complements $s_1$ by reaching requests that are too far away to be served efficiently by the inner excursions alone. (Fig.~\ref{fig:full-partial})
\end{itemize}

Let the outer frontier grow geometrically: $R_j=2^{j-1}, j=1,2,\ldots.$ Define an intermediate point $S_j=\beta R_j.$ Since $\alpha+\beta=1,$ we also have $S_j=(1-\alpha)R_j.$ The intended movement for $s_2$ in excursion $PE_j$ is $S_{j-1}\rightarrow R_j\rightarrow S_j.$ Thus, $s_2$ advances to a new frontier and returns only partway toward $o$, rather than returning all the way to zero (the deport $o$). This partial-return feature of $PE_j$ is central: it allows $s_2$ to retain progress toward distant requests.

Algorithms 3 and 4 are intended to divide requests according to their release time and distance.
For a request $r$ released at time \(a_r\), at distance \(x_r\):
$s_1$ is intended to handle requests whose distance $x_r<a_r$;
$s_2$ handles requests farther from $o$, using its expanding excursions.
The assignment rule is
$s_1:\ x_r<a_r,$ and $s_2:\ x_r\ge a_r$.
This gives a natural distinction between requests that are already close enough to be served by the inner full excursions of $s_1$ and requests that require the outer partial excursions of $s_2$. We will establish in Lemma \ref{lemma:sj1sj} that shows that if the request $r$ with $x_r\in (S_{j-1},S_j]$ is left unserved by $s_2$ (due to the release time $a_r$), then it will be served by $s_1$. 

\subsection{Analysis of the Algorithms}
We first prove that no request is left unserved -- every request released at a finite time is eventually visited by either $s_1$ or $s_2$ after its release. Let a request be $r=(a_r,x_r,w_r)$.  Algorithms 3 and 4 assign requests as follows:
\begin{itemize}
    \item If $x_r<a_r$, assign $r$ to $s_1$.
    \item If $x_r\geq a_r$, assign $r$ to $s_2$. 
\end{itemize}
We prove that every request is eventually served by its assigned server. 

\begin{lemma}
\label{lemma:s1serve}
    Every request in $\mathcal{R}$ assigned to $s_1$ is eventually served. 
\end{lemma}
\begin{proof}
    The \(s_1\) schedule contains an infinite sequence of full excursions $FE_j$ indexed by \(j\), with
$R_j=\beta 2^{j-2},j\ge 3.$
Excursion \(FE_j\) starts at time \(2R_j\) at $o$, and travels outward to distance \(R_j\) before returning to $o$.
Consider any request \(r=(a_r,x_r,w_r)\) assigned to \(s_1\). By the assignment rule,
$x_r<a_r.$
Since \(R_j\to\infty\), we can choose an index \(j\) sufficiently large that
$R_j\ge x_r$ and 
$2R_j\ge a_r.$
During excursion \(FE_j\), the server visits location \(x_r\) at time
$C_r=2R_j+x_r.$
Since \(2R_j\ge a_r\),
$C_r\ge a_r.$
Thus the visit occurs after the request is released, and \(r\) is served by \(s_1\). 
\end{proof}

\begin{lemma}
\label{lemma:s2serve}
    Every request in $\mathcal{R}$ assigned to \(s_2\) is eventually served.
\end{lemma}
\begin{proof}
    The \(s_2\) schedule consists of successive partial excursions. Define
$R_j=2^{j-1},S_j=\beta R_j,S_0=0.$
Partial excursion \(PE_j\) travels outward from \(S_{j-1}\) to \(R_j\), then returns inward to \(S_j\).
The departure time is
$A_j=S_{j-1}+2\alpha(R_j-1).$
Consequently, the outward visit time to any location \(x_r\in[S_{j-1},R_j]\) is
$FD_j(x_r)
=A_j+x_r-S_{j-1}
=x_r+2\alpha(R_j-1).$
First, we show that every location is covered by at least one outward traversal.
The intervals covered by the outward traversals are
$I_j=[S_{j-1},R_j].$
Since
$S_j=\beta R_j<R_j$
and
$S_{j+1}=\beta R_{j+1}=2\beta R_j<2R_j=R_{j+1},$
the intervals overlap successively:
$S_j\le R_j.$
Furthermore,
$S_j=\beta 2^{j-1}\longrightarrow\infty.$
Therefore,
$\bigcup_{j\ge1}[S_{j-1},R_j]=[0,\infty).$
Hence, for every \(x_r\ge0\), there exists an index \(j\) such that
$S_{j-1}\le x_r\le R_j.$
Now consider any request \(r=(a_r,x_r,w_r)\) assigned to \(s_2\).
By the assignment rule,
$x_r\ge a_r.$
Choose a partial excursion \(PE_j\) whose outward traversal covers \(x_r\). Its visit time is
$C_r
=FD_j(x_r)
=x_r+2\alpha(R_j-1).$
Since \(R_j\ge1\),
$C_r\ge x_r\ge a_r.$
Thus \(s_2\) visits \(x_r\) after the request is released, and \(r\) is served.
\end{proof}

\begin{theorem}
    No request in $\mathcal{R}$ is left unserved. 
\end{theorem}
\begin{proof}
    Let \(\mathcal R_1,\mathcal R_2\) denote the requests in $\mathcal{R}$ assigned to \(s_1,s_2\), respectively.
By the assignment rule,
$\mathcal R=\mathcal R_1\dot \cup \mathcal R_2$ and $\mathcal R_1\dot\cap\mathcal R_2=\emptyset$.
By Lemma \ref{lemma:s2}, every request in \(\mathcal R_2\) is eventually served by \(s_2\).
By Lemma \ref{lemma:s1}, every request in \(\mathcal R_1\) is eventually served by \(s_1\).
Therefore,
$\forall r\in\mathcal R, C_r<\infty.$
Thus every request in $\mathcal{R}$ issued in the system is eventually served. 
\end{proof}

We now focus on the competitive guarantee. We prove guarantees separately for $s_1$ and $s_2$. We start with the competitive guarantee for $s_2$ that relies on the partial excursions $PE_j, j=1,2,\ldots.$

\begin{lemma}
\label{lemma:s2}
    Server $s_2$ achieves competitive ratio $1+4\alpha$ for every request it serves. 
\end{lemma}
\begin{proof}
    For $s_2$, write $R_j=2^{j-1}, j=1,2,\ldots,$ and $S_j=(1-\alpha)R_j=\beta R_j.$ Its $j$-th partial excursion $PE_j$ goes from $S_{j-1}$ to $R_j$, then back to $S_j$, where $S_0=0$. 

    Consider a request $r=(a_r,x_r,w_r)$. 
The key visit-time formulas are:
\begin{itemize}
\item {\bf First outward visit to point \(x_r\in(S_{j-1},R_j]\):}
  \(
  FD_j(x_r)=x_r+2\alpha(R_j-1).
  \)
\item {\bf  Return visit, when point \(x_r>S_j\):}
  \(
  BT_j(x_r)=2R_j-x_r+2\alpha(R_j-1).
  \)
\item  {\bf Next outward visit:}
  \(
  FD_{j+1}(x_r)=x_r+4\alpha R_j-2\alpha.
  \)
\end{itemize}
These follow by adding the lengths of the outward and backward portions of the preceding partial excursions $PE_1,\ldots,PE_{j-1}$.

\begin{itemize}
    \item {\bf Case A: $x_r\geq a_r$.} Here $C^*_r=x_r$. If $x_r\leq 1$, $s_2$ visits $x_r$ at time $x_r$. Otherwise choose $j$ with $2^{j-2}<x_r\leq 2^{j-1}=R_j$. Then
\[
\begin{aligned}
\frac{FD_j(x_r)}{x_r}
&=1+\frac{2\alpha(R_j-1)}{x_r}
&\le 1+\frac{2\alpha R_j}{x_r}
<1+4\alpha.
\end{aligned}
\]

Thus the first outward visit gives the desired bound $C_r\leq (1+4\alpha) C^*_r$.

\item {\bf Case B: $x_r<a_r$.}
Now $C^*_r=a_r$. Consider the time at which the request is released.
\begin{itemize}
    
\item [1.] If \(a_r\le F_j(x_r)\), the request is served at \(F_j(x_r)\). Since \(a_r\ge x_r\),
  \[
  \frac{FD_j(x_r)}{a_r}\le\frac{FD_j(x_r)}{x_r}\le1+4\alpha.
  \]
\item  [2.] If \(x_r>S_j\) and \(FD_j(x_r)<a_r\le BT_j(x_r)\), it is served on the return. Since \(a_r>FD_j(x_r)\),
  \[
  \frac{BT_j(x_r)}{a_R}
  \le\frac{BT_j(x_r)}{FD_j(x_r)}
  =1+\frac{2(R_j-d)}{FD_j(x_r)}.
  \]
  Using \(x_r>S_j=(1-\alpha)R_j\) and \(FD_j(x_r)\ge x_r\),
  \[
  \frac{BT_j(x_r)}{FD_j(x_r)}
  \le 1+\frac{2\alpha R_j}{(1-\alpha)R_j}
  =1+\frac{2\alpha}{1-\alpha}
  \le1+4\alpha,
  \]
  where the last inequality holds for \(\alpha\le1/2\).
\item  [3.] If \(a_r>BT_j(x_r)\), the next outward visit serves the request. For \(x_r>S_j\),
  \[
  FD_{j+1}(x_r)-BT_j(x_r)=2(x_r-S_j)\le2\alpha R_j,
  \]
  and \(BT_j(x_r)\ge R_j\). Hence
  \[
  \frac{FD_{j+1}(x_r)}{a_r}
  \le\frac{FD_{j+1}(x_r)}{BT_j(x_r)}
  \le1+2\alpha.
  \]
\item [4.] Finally, if \(x_r\le S_j\), there is no return crossing of \(x_r\) in excursion \(PE_j\). If the request arrives after \(FD_j(x_r)\), it is served at \(FD_{j+1}(x_r)\). Since
  \[
  FD_{j+1}(x_r)-FD_j(x_r)=2\alpha R_j,\qquad FD_j(x_r)\ge x_r>R_j/2,
  \]
  we get
  \[
  \frac{FD_{j+1}(x_r)}{a_r}
  \le\frac{FD_{j+1}(x_r)}{FD_j(x_r)}
  \le1+4\alpha.
  \]
  \end{itemize}
Thus the desired bound becomes $C_r\leq (1+4\alpha) C^*_r$ combining the ratios in sub-cases 1--4.
\end{itemize}
Consequently, combining the competitive ratios for Cases A and B, $C_r
\le(1+4\alpha) C^*_r.$
\end{proof}

\begin{lemma}
\label{lemma:s1}
    Server $s_1$ achieves competitive ratio $\max\{3\beta,2\}$ for every request it serves. 
\end{lemma}
\begin{proof}
    For $s_1$, the full excursions $FE_1$ and $FE_2$ each have radius $\beta$, so their duration is $2\beta$. For $FE_j, j\geq 3,$ define $R_j=\beta2^{j-2}.$ $FE_j$ starts at time $2R_j$ and has duration $2R_j$. It moves from $o$ to $R_j$, then returns to $o$. Consider a request $r=(a_r,x_r,w_r)$. 

    \begin{itemize}
    \item {\bf Case A: Early release, $a_r<4\beta$.} Since release times are integers, only \(a_r=1\), \(a_r=2\), and $a_r=3$ need consideration. $a_r=0$ is handled by $s_2$ (Lemma \ref{lemma:s2}). 
\begin{itemize}
\item  If \(a_r=1\): Since $\beta>1/2$, at time 1, \(s_1\) is returning from its first excursion $FE_1$ and is at
\(
2\beta-1=\beta-\alpha.
\)
If \(x_r\le \beta-\alpha\), the return movement in $FE_1$ serves $r$ by time \(2\beta-x_r\). If \(x_r>\beta-\alpha\), it is served on the outward movement of $FE_2$, by time
\(
2\beta+x_r\le3\beta.
\) That is, $C_r\leq 3\beta C^*_r.$

\item  If \(a_r=2\): At time 2, \(s_1\) is moving outward on its $FE_2$, at position
\(
2-2\beta=2\alpha.
\)
If \(x_r\le 2\alpha\), then $r$ is served on the return movement of $FE_2$ by time at most \(4\beta\). If \(x_r>2\alpha\), then $r$ is served on the outward movement of $FE_2$ by time at most \(3\beta\). In either case, $C_r \leq (4\beta/2) C^*_r\leq 2\beta C^*_r< 3\beta C^*_r$. 

\item  If \(a_r=3\): At time 3, if $\beta\leq 3/4$, $4\beta\leq 3$, and hence $a_r$ will be considered a later release and hence handled in Case B below. However if $\beta>3/4,$ \(s_1\) is running the return traversal of $FE_2$ at time 3, at position $4\beta-3=1-4\alpha$. 
If \(x_r\le 1-4\alpha\), then $r$ is served on the return traversal of $FE_2$ by time at most \(4\beta\). If \(x_r>1-4\alpha\), then $r$ is served on the outward movement of $FE_3$ (case B) by time at most \(6\beta\). In either case, $C_r \leq (6\beta/3) C^*_r\leq 2\beta C^*_r< 3\beta C^*_r$. 
\end{itemize}
So the early-release cases satisfy the claimed bound. 

\item {\bf Case B: Later release, \(a_r\ge4\beta\).}
Choose \(j\ge3\) so that the release occurs during \(FE_j\). There are two possibilities. Recall $R_j=\beta2^{j-2}.$
\begin{itemize}
    
\item  {\bf Outward traversal: \(2R_j\le a_r\le3R_j\).} Since \(s_1\) reaches every point up to \(R_j\) during $FE_j$, a request served by $FE_j$ has \(x_r\le R_j\). It is served no later than the end of $FE_j$ at the depot $o$, at \(4R_j\). Therefore, $C_r\leq \frac{4R_j}{a_r} C^*_r\leq \frac{4R_j}{2R_j}C^*_r\leq 2 C^*_r$.

\item {\bf  Return traversal: \(3R_j<a_r\le4R_j\).} A request served by \(s_1\) in this phase has \(a_r\le R_j\). It is reached on the outward movement of \(FE_{j+1}\) at \(4R_j+a_r\). Thus, $C_r\leq \frac{5R_j}{a_r} C^*_r\leq \frac{5R_j}{3R_j}C^*_r=\frac{5}{3} C^*_r\leq 2 C^*_r$. 
\end{itemize}

    \end{itemize}
    Combining the competitive ratios of the Cases A and B, $C_r\leq \max\{3\beta,2\} C^*_r.$ 
\end{proof}

We now finally consider the interval $(S_{j-1},S_j]$. Notice that the outward traversal of $PE_j$ of $s_2$ starts from $S_{j-1}$, reaches $R_j$, and returns to $S_j$ ending $PE_j$ at $S_j$.  $PE_{j+1}$ of $s_2$ starts from $S_j$, reaches $R_{j+1}$, and returns to $S_{j+1}$.  Observe that $S_{j-1}<S_j<R_j<S_{j+1}<R_{j+1}<S_{j+2}<R_{j+2}<\ldots.$ Thus, after $PE_j$ ends at $S_{j}$ $s_2$ never returns to any location $x\leq (S_{j-1},S_j]$.
The responsibility to serve any request $r$ with $x_r\in (S_{j-1},S_j]$ left unserved by $s_2$, if any, falls to $s_1$.  Lemma \ref{lemma:s1} establishes the competitive ratio only for the requests with locations already within the traversal of $s_1$.  
We prove the following lemma which shows that each request $r$ with $x_r\in (S_{j-1},S_j]$ left unserved by $s_2$ do not increase the competitive ratio for $s_1$ established in Lemma \ref{lemma:s1}. 

\begin{lemma}
\label{lemma:sj1sj}
Consider a request $r=(a_r,x_r,w_r)$ with $x_r\in (S_{j-1},S_j]$. If $r$ is left unserved by $s_2$, $s_1$ serves it with competitive ratio $3\beta$ for $j=1,2,3$. For $j\geq 4,$ the competitive ratio becomes $\max\{\frac{2^{j-1}\beta+2^j\beta}{2^{j-1}\beta+2^j\alpha -2\alpha},\frac{2^{j-2}\beta+2^j\beta}{2^{j-2}\beta+2^j\alpha -2\alpha}\}$.
\end{lemma}
\begin{proof}
We need two things for any request $r$ with $x_r\in (S_{j-1},S_j]$ that is left unserved by $s_2$: the algorithm cost $C_r$ and the optimal cost $C^*_r$. 

\vspace{2mm}
\noindent{\bf Boundary Cases -- $j=1,2,3$.}
For $j=1$,
there does not exist any request $r$ in $(S_0,S_1]$ left unserved by $s_2$. If  such $r$ exists in $(S_1,S_2]$, i.e., $j=2$, then $a_r\geq 2$ due to Equation 2, i.e., $C^*_r\geq a_r\geq 2$.  If such $r$ exists in $(S_2,S_3]$, i.e., $j=3$, then $C^*_r\geq 4$.

\vspace{2mm}
\noindent{\bf Regular Cases -- $j\geq 4$.} For $x_r\in (S_{j-1},S_j],j\geq 4$, we proceed as follows.

\begin{itemize}
\item {\bf The minimum release time $a_r$ of $r$ giving $C^*_r$.} 
For any $r$ with $x_r\in (S_{j-1},S_j]$ to be not served by $s_2$, $r$ should arrive after $s_2$ passed through $x_r$ in its outward traversal of $PE_j$. 
Therefore, $a_r$ is lower bounded by the following term:
$$C^*_r\geq a_r> FD_j(x_r)=x_r+2\alpha(R_j-1)=x_r+2^j\alpha-2\alpha,$$ since $(S_{j-1},S_j]$ is completely contained inside $(S_{j-1},R_j]$ as $S_j<R_j$.  

\item {\bf The maximum time for  $s_1$ to visit $x_r\in (S_{j-1},S_j]$ giving $C_r$.} Notice that $S_{j-1}=\beta R_{j-1}$ and $S_j=\beta R_j$. We also have that $R_j=2R_{j-1}$. Therefore, $S_j=2S_{j-1}$. 
We now find the first full excursion $FE_i$ such that its outward traversal visits the interval $(S_{j-1},S_j]$ entirely. We need index $i$ such that $FE_i$ reaches $S_j$ in its outward traversal. 
For $i=1$ and $i=2$, $s_1$ only reaches $\beta=\beta 2^0=\beta R_1.$
In $i=3$, $s_1$ reaches $\beta 2^{i-2} =\beta R_2.$
Therefore, at $i=j+1$, $FE_i$ reaches $\beta 2^{i-2}=\beta 2^{j+1-2}=\beta 2^{j-1}=\beta R_j$.
We now need to find the time in which $x_r$ is visited by $s_1$ during $FE_i$. 
We need the sum of the following terms.
\begin{itemize}
\item {\bf The end time $End(FE_{i-1})$ of $FE_{i-1}$:} Since $i=j+1$, we need to find the sum of the durations $Dur(FE_l)$ of $FE_1,\ldots,FE_{j}.$ Therefore,

$$End(FE_{i-1})=\sum_{l=1}^{j}Dur(FE_l)=2\beta+2\beta+\sum_{l=3}^j 2^{l-1}\beta=2^j\beta.$$

\item {\bf The length $Len_i$ of the part of the outward traversal of $FE_i$ until $x_r$ is visited:} Since $FE_i$ starts from $o$, $Len_i=x_r$. 
%
\end{itemize}
Therefore, combining the two terms, $C_r\leq End(FE_{i-1})+Len_i=x_r+2^j\beta.$
\end{itemize}
Since $x_r\in (S_{j-1},S_j],$ $2^{j-2}\beta < x_r\leq 2^{j-1}\beta.$
Therefore, for any $j\geq 4$,
\[
\begin{aligned}
\frac{C_r}{C^*_r} & \leq \frac{x_r+2^j\beta}{x_r+2^j\alpha -2\alpha}.
\end{aligned}
\]

\noindent{\bf Competitive Analysis for the Boundary Cases.} For $j=1$, $r$ does not exists and hence no competitive analysis required.
For $j=2,$ since $C^*_r\geq 2$, setting minimum $x_r>2^{j-2}\beta=\beta$, 
$\frac{C_r}{C^*_r}  \leq \frac{x_r+2^j\beta}{2}\leq 5\beta/2< 3\beta,$
whereas, setting maximum $x_r\leq 2^{j-1}\beta=2\beta$, $\frac{C_r}{C^*_r}  \leq \frac{x_r+2^j\beta}{2}\leq 6\beta/2\leq 3\beta$.
Similarly, for $j=3$, since $C^*_r\geq 4$, setting minimum $x_r>2^{j-2}\beta=2\beta,$ $\frac{C_r}{C^*_r}  \leq \frac{x_r+2^j\beta}{4}\leq 10\beta/4 =5/2\beta < 3\beta,$
whereas, setting maximum $x_r\leq 2^{j-1}\beta=4\beta$, $\frac{C_r}{C^*_r}  \leq \frac{x_r+2^j\beta}{4}\leq 12\beta/4\leq 3\beta$.

\vspace{2mm}
\noindent{\bf Competitive Analysis for the Regular Cases.}
For $j\geq 4$, we obtain setting minimum $x_r>2^{j-2}\beta,$
\[
\begin{aligned}
\frac{C_r}{C^*_r} & \leq \frac{x_r+2^j\beta}{x_r+2^j\alpha -2\alpha}\leq \frac{2^{j-2}\beta+2^j\beta}{2^{j-2}\beta+2^j\alpha -2\alpha},
\end{aligned}
\]
whereas setting maximum $x_r\leq 2^{j-1}\beta$, we obtain
\[
\begin{aligned}
\frac{C_r}{C^*_r} & \leq \frac{x_r+2^j\beta}{x_r+2^j\alpha -2\alpha}\leq \frac{2^{j-1}\beta+2^j\beta}{2^{j-1}\beta+2^j\alpha -2\alpha}.
\end{aligned}
\]
The theorem follows.
\end{proof}

\begin{theorem}
\label{theorem:2143}
    Algorithms 3 and 4 collectively are 2.143-competitive on a half-line for $2$-Line-TRP under the integer-scale-separation condition of Equation 2. 
\end{theorem}

\begin{proof}
We have the competitive ratio for $s_1$ and $s_2$ (Algorithms 3 and 4) as follows combining the boundsa from Lemmas \ref{lemma:s2}, \ref{lemma:s1},  and \ref{lemma:sj1sj}. 
\[
\begin{aligned}
\frac{C_r}{C^*_r} \leq \max\{1+4\alpha, 2, 3\beta, \frac{2^{j-1}\beta+2^j\beta}{2^{j-1}\beta+2^j\alpha -2\alpha},\frac{2^{j-2}\beta+2^j\beta}{2^{j-2}\beta+2^j\alpha -2\alpha}\},
\end{aligned}
\]
where  $j\geq 4$ for the competitive terms containing $j$. 
We take two principle terms $1+4\alpha$ and $3\beta$ and balance them: $1+4\alpha=3\beta$. Since we assume $\alpha+\beta=1$, we can have $1+4\alpha=3-3\alpha\Longrightarrow \alpha = 2/7.$  Therefore $\beta=1-\alpha=1-2/7=5/7.$
Consequently, $1+4\alpha=1+8/7=15/7\approx2.143$. Also $3\beta=15/7\approx2.143.$
Setting $j\geq 4$, $\alpha=2/7$, and $\beta=5/7$, 
\[
\begin{aligned}
\frac{2^{j-1}\beta+2^j\beta}{2^{j-1}\beta+2^j\alpha -2\alpha}  = & \frac{2^{j-1}3\beta}{2^{j-1}(\beta+2\alpha) -2\alpha}\\
= & \frac{15/7 \cdot 2^{j-1}}{9/7 \cdot 2^{j-1} -4/7}\\
= & \frac{15.2^{j-1}}{9\cdot 2^{j-1}-4} \\ \leq & \frac{15\cdot 2^{j-1}}{8\cdot 2^{j-1}}\leq \frac{15}{8}<2,
\end{aligned}
\]
since $9\cdot 2^{j-1}-4\geq 8\cdot 2^{j-1}$ is equivalent to $2^{j-1}\geq 4,$ which holds exactly when $j\geq 3$. 
Similarly,
\[
\begin{aligned}
\frac{2^{j-2}\beta+2^j\beta}{2^{j-2}\beta+2^j\alpha -2\alpha}  = & \frac{2^{j-2}5\beta}{2^{j-2}(\beta+4\alpha) -2\alpha} \\
 = & \frac{25/7\cdot 2^{j-2}}{13/7\cdot 2^{j-2}-4/7} \\  = & \frac{25\cdot 2^{j-2}}{13\cdot 2^{j-2}-4}\\  \leq &  \frac{25\cdot 2^{j-2}}{12\cdot 2^{j-2}} \leq
\frac{25}{12}\leq 2.083,
\end{aligned}
\]
since $13\cdot 2^{j-2}-4\geq 12\cdot 2^{j-2}$ is equivalent to $2^{j-2}\geq 4,$ which holds exactly when $j\geq 4$. The theorem follows.
\end{proof}

\noindent {\bf Proof of Theorem \ref{theorem:k-Line-TRP-Integer}.}
\begin{proof}
Having 4 servers, $s_1,\ldots,s_4$, Algorithms 3 and 4 for $s_1,s_2$ can be replicated to the opposite half-line for servers $s_3,s_4$, respectively, As in Algorithm 2 for $k$-Line-TRP. The two servers assigned to the same half-line always work on that half-line, one using full excursions and another using partial excursions. Then, the proof of Theorem \ref{theorem:k-Line-TRP} can be extended to achieve $\mathrm{ALG}\leq 2.143 \cdot \mathrm{OPT}$ for $4$-Line-TRP, as the competitive ratio on each half-line is 2.143 as proved in Theorem \ref{theorem:2143}.  
\end{proof}

\section{$k$-Line-U-DARP}
\label{sec:k-Line-U-DARP}
The pseudocode is in Algorithm 5. 
Given $k=2s,s\geq 1,$ servers, we assign $s$ servers, $s_1,\ldots, s_s$, to the negative half-line $\mathbb{R}^-$ and the rest $s_{s+1},\ldots,s_k$ to the positive half-line $\mathbb{R}^+$.
A request \(r\) is specified by a quadruple $
(a_r,p_r,d_r,w_r),$
where \(a_r\geq 0\) is the release time,
\(p_r\in\mathbb R\) is the pickup location,
\(d_r\in\mathbb R\) is the delivery location, and
\(w_r>0\) is the weight of the request.
A request must be picked up no earlier than its release time $a_r$ and every passenger must eventually be delivered to its destination $d_r$. Let $\gamma=|p_r|$ and $\delta=|d_r|$. 
Algorithm 5 distinguishes three request types based on the pickup and delivery locations.  
\begin{itemize}
    \item {\bf Same-side outward requests.} pickup and delivery are on the same half-line, $\gamma\leq \delta$.
    \item {\bf Same-side return requests.} pickup and delivery are on the same half-line, $\gamma> \delta$.
    \item {\bf Cross-side requests.} pickup and delivery are on the opposite half-lines.
\end{itemize}
Locations at $o$ can be assigned to either half-line using a fixed tie-breaking convention. A request with $d_r=0$ is delivered at $o$.  

We use the staggered geometric excursion schedule similar to Section \ref{sec:k-Line-TRP} but with some important changes. We do not use bootstrap excursions.       
We set $q=2^{1/s}$, 
$T_n=q^{n},$ for $n=0,1,2,\ldots,$ 
and $G(x)=\min\{T_n:T_n\geq x\}$ for each $x\geq 1$.  The regular excursions start from time $1$ in the cyclic order.  
Excursion $E_1$ starts at time $T_1=1$ by server $s_1$. Excursion $S_2$ starts at $T_2=q^1$ by server $s_2$. The excursion $E_{s+1}$ starts at $T_{s+1}=q^s$ by server $s_1$.
The phase $n$ is denoted by $[T_n,T_{n+1}]$. The duration of phase $n$ is $\Delta_n=(q-1)q^{n}.$ Thus, phase (equivalently, excursion) durations grow geometrically.
The reason for geometric scaling is that a request with large pickup-delivery distance should not incur the same fixed delay as a short request. Larger phases allow the algorithm to accommodate increasingly large transportation distances.
In each half-line, assigned server $s_i$ performs excursions in the cyclic order, i.e., if $s_i$ (on $\mathbb{R}^-$) performs an excursion $E_n$ departing at $T_n$, then it travels from $o$ to distance $R_n=T_n/2$ on its assigned half-line and then returns to $o$. Therefore, excursion $E_n$ starts at time $T_n$ and ends at time $T_n+2R_n=2T_n$. Since $q^s=2,$ we have $2T_n=T_{n+s}$. Thus, each server returns to $o$ exactly when its next excursion is scheduled to depart.  

\vspace{3mm}
\noindent\fbox{\begin{minipage}{\textwidth}
\label{box}
\noindent {\bf Algorithm 5: $Staggered\_Excursions\_With\_Handovers$}

\noindent ~~~~~{\bf Input:} $k\geq 2s, s\geq 1,$ servers each with unlimited capacity, parameter \(q>1\)

\noindent ~~~~~{\bf Parameters:} $q=2^{1/s}, T_n=q^n$, for $n\geq 0, R_n=T_n/2, 
G(x)=\min\{T_n:T_n\geq x\},$ for $x\geq 1$.

\noindent ~~~~~Assign servers $s_1,\ldots,s_{k}$ to the negative half-line and $s_{s+1},\ldots, s_k$ to the positive half-line. 

\noindent ~~~~~On each half-line, server $s_i$ performs excursions in the cyclic order.

\noindent ~~~~~ {\bf For each} request $r=(a_r,p_r,d_r,w_r)$ upon its release at time $a_r: \gamma=|p_r|,\delta=|d_r|$

\noindent ~~~~~~~~~~{\bf If} $p_r$ and $d_r$ are on the same side with $\gamma \leq \delta$ (same-side outward request):

\noindent ~~~~~~~~~~~~~Assign $r$ to the excursion departing at $T_m=G(x)$ with $x=\max\{1,a_r-\gamma,2\delta\}$

\noindent ~~~~~~~~~~{\bf If} $p_r$ and $d_r$ are on the same side with $\gamma> \delta$ (same-side return request):

\noindent ~~~~~~~~~~Assign $r$ to the excursion departing at $T_m=G(x)$ with $x=\max\{1,2\gamma,(a_r+\gamma)/2\}$

\noindent ~~~~~~~~~~{\bf If} $p_j$ and $d_j$ are on the opposite sides (cross-side request):

\noindent ~~~~~~~~~~~~~Assign $r$ to the pickup-side excursion departing at  $T_m=G(x)$ with $x=\max\{1,2\gamma,(a_r+\gamma)/2\}$

\noindent ~~~~~~~~~~~~~Assign $r$ to the delivery-side excursion departing at  $D_m=G(x)$ with $x=\max\{2T,2\delta\}$

\noindent ~~~~~At depart time $T_m$:

\noindent ~~~~~~~~~~{\bf Outward excursion:} the assigned server travels to $R_m$, visiting outward-request pickups 

\noindent ~~~~~~~~~~and deliveries as well as delivering cross-side passengers in increasing distance order.  

\noindent ~~~~~~~~~~{\bf Return excursion:} the assigned server returns from $R_m$, visiting return-request pickups 

\noindent ~~~~~~~~~~and deliveries as well as picking up cross-side passengers in decreasing distance order. 

\noindent ~~~~~At the depot $o$:

\noindent ~~~~~~~~~~{\bf Handover:} transfer cross-side passengers to their assigned destination-side servers.


\end{minipage}}
\vspace{2mm}

The algorithm assigns each request to one or two geometric excursions, depending on its type. Its assignment decisions depend on the request's release time and locations, but not on its weight since weight has no impact in our request-wise competitive analysis.

\begin{figure}[t] 
     \centering
         \includegraphics[width=0.8\textwidth]{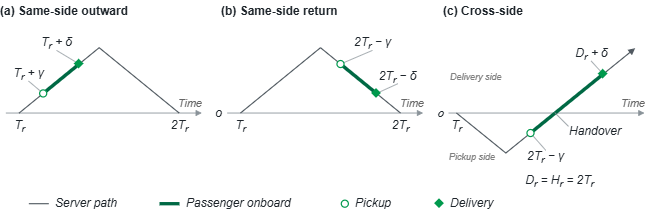}
   \vspace{-2mm}      
     \caption{An illustration of how a request $r$ is pickedup and delivered depending on whether $r$ is a ({\bf left}) same-side outward request, ({\bf middle}) same-side return request, or ({\bf right}) cross-side request.
}
     \label{fig:DARP-routes}
     \vspace{-2mm}
\end{figure}

\vspace{2mm}
\noindent{\bf Same-side Outward Requests.} 
Define 
$T_r=G(\max\{1,a_r-\gamma,2\delta\}).$ Assign request $r$ to the excursion on its half-line departing at time $T_r$. $r$ is picked up on the outward traversal at time $P_r=T_r+\gamma$ and delivered on the outward traversal at time $C_r=T_r+\delta.$ (Fig.~\ref{fig:DARP-routes} (left))

\vspace{2mm}
\noindent{\bf Same-side Return Requests.} 
Define 
$T_r=G(\max\{1,2\gamma,\frac{a_r+\gamma}{2}\}).$ Assign request $r$ to the excursion on its half-line departing at time $T_r$. $r$ is picked up on the return traversal at time $P_j=2T_r-\gamma$ and delivered on the return traversal at time $C_r=2T_j-\delta.$ (Fig.~\ref{fig:DARP-routes} (middle))

\vspace{2mm}
\noindent{\bf Cross-side Requests.} 
Define 
$T_r=G(\max\{1,2\gamma,\frac{a_r+\gamma}{2}\}).$
The pickup-side server collects $r$ on return traversal and brings it to the depot by time $H_r=2T_r$. $r$ is then handed over to a server assigned to the destination half-line. Define the destination-side departure time $D_r=G(\max\{2T_r,2\delta\}).$ The destination-side server delivers the package on its outward traversal, giving
\(C_r=D_r+\delta
\) (Fig.~\ref{fig:DARP-routes} (right)).
We show in Lemma \ref{lemma:available} that the destination-side server is available at time \(D_r\). 

\vspace{2mm}
\noindent{\bf Request Serving and Event Ordering.}
We now describe how all requests assigned to a common excursion are served.  
An excursion departing at \(T_n\) has two traversals:
\begin{itemize}
\item {\bf An outward traversal}, during which the server moves from \(0\) to \(R_n=T_n/2\). For outward traversal, the event list maintained by Algorithm 5 contains (i) pickups of same-side outward requests, (ii) deliveries of same-side outward requests, and (iii) deliveries of cross-side requests handed over at $o$ for this excursion. These events are processed in non-decreasing order of distance from $o$. At a location where a pickup and delivery coincide for the same request, the pickup is performed first.
\item {\bf A return traversal}, during which the server moves from \(R_n\) back to \(0\). The event list contains (i) pickups of same-side return requests, (ii) deliveries of same-side return requests, and (iii) pickups of cross-side requests that must be handed over at $o$. These events are processed in non-increasing order of distance from $o$.
\end{itemize}

The server carries all passengers assigned to its excursion. Unlimited capacity ensures that the number of simultaneously carried passengers does not affect feasibility.
A request released after an excursion departs is inserted into that excursion's event list if its designated pickup event has not yet occurred. The release-time conditions given in $T_r$ for all three types of requests guarantee precisely this property. Each server moves at unit-speed at all times.



\subsection{Analysis of the Algorithm}
We start with the feasibility of Algorithm 5 with respect to pickup, excursion, delivery, and route. We start with the following server availability lemma which plays a crucial role. 

\begin{lemma}
\label{lemma:available}
    Every server $s_i$ is available at $o$ at the beginning of each of its assigned excursions. In particular, all depot handovers can be performed without delaying the excursion schedule.
\end{lemma}
\begin{proof}
    A server assigned to excursion \(E_n\) returns at \(T_{n+s}\). Its next assigned excursion  has index \(n+s\), and therefore departs at precisely the time \(T_{n+s}\).
\end{proof}

\begin{lemma}
\label{lemma:pickup}
  Every request is picked up no earlier than its release time.   
\end{lemma}
\begin{proof}
    For a same-side outward request, the pickup time is \(T_r+\gamma\). From $T_r=G(\max\{1,a_r-\gamma,2\delta\})$,
$T_r\geq a_r-\gamma.$
Hence
$
P_r=T_r+\gamma\geq a_r.
$
For a same-side return request, $T_r=G(\max\{1,2\gamma,\frac{a_r+\gamma}{2}\})$ gives
$
T_r\geq\frac{a_r+\gamma}{2}.
$
Therefore
$
P_r=2T_r-\gamma\geq a_r.
$
The same argument applies to the pickup-side excursion of a cross-side request, using $T_r=G(\max\{1,2\gamma,\frac{a_r+\gamma}{2}\})$. Thus every request is picked up after its release time.
\end{proof}

\begin{lemma}
\label{lemma:excursion-radius}
    Every pickup and delivery event assigned to an excursion lies within that excursion's radius.
\end{lemma}
\begin{proof}
    For a same-side outward request, $T_r=G(\max\{1,a_r-\gamma,2\delta\})$ gives \(T_r\geq2\delta\). Since \(\gamma\leq \delta\),
\(
\gamma\leq \delta\leq T_r/2.
\)
For a same-side return request, $T_r=G(\max\{1,2\gamma,\frac{a_r+\gamma}{2}\})$ gives \(T_r\geq2\gamma\), so
\(
\gamma\leq T_r/2.
\)
Since \(\delta<\gamma\), the delivery location is also within the excursion radius.
For a cross-side request, the pickup-side excursion satisfies \(T_r\geq2\gamma\), so its pickup is within radius \(T_r/2\). The destination-side excursion satisfies \(D_r\geq2\delta\), so its delivery is within radius \(D_r/2\).
\end{proof}

\begin{lemma}
\label{lemma:eventordering}
    Every excursion can serve all requests assigned to it using the event ordering we described under ``request serving and event ordering.'' 
\end{lemma}
\begin{proof}
    Consider an outward traversal. All outward-request pickups and deliveries are ordered by increasing distance. For every same-side outward request, its pickup distance is no greater than its delivery distance. Consequently, its pickup event occurs before its delivery event.
Cross-side packages assigned for delivery on the excursion are already available at $o$ before departure. They can therefore be delivered during the outward traversal.

Now consider the return traversal. All return-request pickups and deliveries are ordered by decreasing distance. For every same-side return request, the pickup distance is strictly greater than its delivery distance. Thus its pickup event occurs before its delivery event. Cross-side packages are picked up on the return traversal and carried to $o$ for handover.
The route never requires the server to reverse direction within either traversal. All events are within the excursion radius by Lemma \ref{lemma:excursion-radius}. Unlimited capacity eliminates capacity conflicts.

It remains to verify online insertion. For an outward request $r$, its release time satisfies
\(
a_r\leq T_r+\gamma.
\)
Thus, when it is released during the outward traversal, the server has not yet passed its pickup location. For a return request or a cross-side pickup, the corresponding condition is
\(
a_r\leq2T_r-\gamma.
\)
Thus the return pickup event has not yet occurred when $r$ is released. The event lists can therefore be updated without changing any previously scheduled event time.

Every excursion $E_n$ finishes at its prescribed return time \(2T_n\), and Lemma \ref{lemma:available} guarantees that the server is available for its next excursion.
\end{proof}

\begin{lemma}
    Algorithm 5 is a feasible online algorithm for any $k$-Line-U-DARP instance under the scale-separation condition of Equation 3.
\end{lemma}
\begin{proof}
    Every request $r$ is assigned using only its release time $a_r$, pickup location $p_r$, and delivery location $d_r$. Lemmas \ref{lemma:pickup}–\ref{lemma:eventordering} establish release-time feasibility, excursion reachability, and route feasibility. Lemma \ref{lemma:available} establishes server synchronization and the feasibility of depot handovers. Therefore all requests can be picked up, transferred when necessary, and delivered without violating any constraint.
\end{proof}

We now analyze the competitive bound. For request $r=(a_r,p_r,d_r,w_r)$, 
let $x=\max\{a_r,\gamma\}$.  The optimal cost $C^*_r\geq L_r=x+|\gamma-\delta|$ and we denote by $C_r$ the cost of Algorithm 5. 
For same-side requests, $|p_r-d_r|=|\gamma-\delta|.$ For cross-side requests, $|p_r-d_r|=\gamma+\delta.$

\begin{lemma}
\label{lemma:xge1}
    For every $x\geq 1$, $x\leq G(x)\leq qx.$
\end{lemma}
\begin{proof}
    By definition, \(G(x)\geq x\). If \(G(x)=T_n\), then either \(n=0\), in which case \(x=1\), or \(T_{n-1}<x\leq T_n\). Thus
\(
G(x)=T_n=qT_{n-1}<qx.
\)
This proves the lemma.
\end{proof}

\begin{lemma}
\label{lemma:same-side-outward}
For every same-side outward request $r$,
\(
C_r\leq(2q+1)C^*_r.
\)
\end{lemma}
\begin{proof}
    Here \(\gamma\leq \delta\), and
\(
L_r=x+\delta-\gamma.
\)
Let
\(
Y=\max\{1,a_r-\gamma,2\delta\}.
\)
By $T_r=G(\max\{1,a_r-\gamma,2\delta\})$ and Lemma \ref{lemma:xge1},
\(
C_r=T_r+\delta=G(Y)+\delta\leq qY+\delta.
\)
We claim that \(Y\leq2L_r\). Indeed,
\(
1\leq L_r
\)
by Equation 3,
\(
a_r-\gamma\leq L_r
\)
because \(x\geq a_r\), and
\(
2\delta\leq2L_r
\)
because \(x\geq \gamma\).
Therefore
\(
C_r\leq2qL_r+\delta.
\)
Also \(\delta\leq L_r\), so
\(
C_r\leq(2q+1)L_r\leq (2q+1)C^*_r.
\)
\end{proof}

\begin{lemma}
\label{lemma:cross-side}
    For every cross-side request,
\(
C_r\leq(2q+1)C^*_r.
\)
\end{lemma}
\begin{proof}
    Here
\(
L_r=x+\gamma+\delta.
\)
Let
\(
Y=\max\left\{1,2\gamma,\frac{a_r+\gamma}{2}\right\}.
\)
By $T_r=G(\max\{1,2\gamma,\frac{a_r+\gamma}{2}\})$ and Lemma \ref{lemma:xge1},
\(
T_r=G(Y)\leq qY.
\)
We have
\(
1\leq L_r, 2\gamma\leq L_r,
\frac{a_r+\gamma}{2}\leq L_r.
\)
The last inequality follows from \(a_r\leq x\) and \(\gamma\leq x\). Hence
\(
T_r\leq qL_r.
\)

Now \(H_r=2T_r\) is itself a geometric epoch. Consequently, the destination departure time in $D_r=G(\max\{2T_r,2\delta\})$ satisfies
\(
D_r=\max\{H_r,G(2\delta)\}.
\)
By Lemma \ref{lemma:xge1},
\(
G(2\delta)\leq2q\delta.
\)
Using $T_r=qL_r$ and \(\delta\leq L_r\), we obtain
\(
D_r\leq\max\{2qL_r,2qL_r\}=2qL_r.
\)
Therefore
\(
C_r=D_r+\delta
\leq2qL_r+L_r
=(2q+1)L_r\leq (2q+1)C^*_r.
\)
\end{proof}

\begin{lemma}
\label{lemma:same-side}
    For every same-side return request,
\(
C_r\leq(4q-1)C^*_r.
\)
\end{lemma}
\begin{proof}
    Here \(\gamma>\delta\), and
\(
L_r=x+\gamma-\delta.
\)
Let
\(
Y=\max\left\{1,2\gamma,\frac{a_r+\gamma}{2}\right\}.
\)
By $T_r=G(\max\{1,2\gamma,\frac{a_r+\gamma}{2}\})$ and Lemma \ref{lemma:xge1},
\(
C_r=2G(Y)-\delta\leq2qY-\delta.
\)
It is enough to prove
\(
2qY-\delta\leq(4q-1)L_r.
\)

We consider the three terms defining \(Y\).

\begin{itemize}
    \item 
{\bf Case 1: \(Y=1\).}
Since \(L_r\geq1\) and \(q\geq1\),
\(
2qY-\delta\leq2q\leq4q-1
\leq(4q-1)L_r.
\)

\item {\bf Case 2: \(Y=2\gamma\).}
Since \(x\geq \gamma\),
\(
L_r=x+\gamma-\delta\geq2\gamma-\delta.
\)
Thus
\[
\begin{aligned}
(4q-1)L_r-(4q\gamma-\delta)
&\geq(4q-1)(2\gamma-\delta)-4q\gamma+\delta\\
&=(4q-2)(\gamma-\delta)\\
&\geq0.
\end{aligned}
\]

This proves $2qY-\delta\leq (4q-1)L_r$ in this case.

\item {\bf Case 3: \(Y=(a_r+\gamma)/2\).}
We have
\(
2qY-\delta=q(a_r+\gamma)-\delta.
\)
If \(a_r\geq \gamma\), then \(x=a_r\), so \(L_r=a_r+\gamma-\delta\). Therefore
\[
\begin{aligned}
&(4q-1)L_r-\big(q(a_r+\gamma)-\delta\big)\\
&=(3q-1)(a_r+\gamma)-(4q-2)\delta\\
&\geq(3q-1)(a_r+\gamma)-(4q-2)\gamma\\
&=(3q-1)a_r-(q-1)\gamma\\
&\geq2q\gamma\\
&\geq0.
\end{aligned}
\]

If \(\gamma\geq a_r\), then \(x=\gamma\), so \(L_r=2\gamma-\delta\). Hence
\[
\begin{aligned}
&(4q-1)L_r-\big(q(a_r+\gamma)-\delta\big)\\
&=(7q-2)\gamma-qa_r-(4q-2)\delta\\
&\geq(6q-2)\gamma-(4q-2)\delta\\
&\geq2q\gamma\\
&\geq0.
\end{aligned}
\]
\end{itemize}

Thus $2qY-\delta\leq (4q-1)L_r\leq (4q-1)C^*_r$ holds in all cases, since $C^*_r\geq L_r$, completing the proof.
\end{proof}


\noindent{\bf Proof of Theorem \ref{theorem:k-Line-U-DARP}.}

\begin{proof}
    By Lemmas \ref{lemma:same-side-outward}--\ref{lemma:same-side}, every request satisfies $C_r\leq (4q-1)C^*_r$, since $q> 1$. 
    Summing over all requests gives the total cost of Algorithm 5
    $$\mathrm{ALG}=\sum_{r\in \mathcal{R}}C_r\leq (4q-1) \sum_{r\in \mathcal{R}} C^*_r.$$ We do not use $w_r$ as it has no effect on the request-wise competitive ratio we analyze. 
    We have that $\mathrm{OPT}\geq \sum_{r\in \mathcal{R}}C^*_r.$
    Consequently, $\mathrm{ALG}\leq (4q-1)\mathrm{OPT}.$ Finally, since $q=2^{1/s}=q^{2/k},$ $\mathrm{ALG}\leq (4\cdot 2^{2/k}-1)\mathrm{OPT}$ for $k$-Line-U-DARP with $k=2s,s\geq 1,$ servers.
\end{proof}

\section{Concluding Remarks}
\label{section:conclusion}
We have presented three simple algorithms under a practically-motivated assumption of scale-separation in the input sequence, that isolates the pathological behavior of the adversary to the online algorithm by isolating the near-depot regime from the operationally-relevant regime. We have shown that, for $k$-Line-TRP, a simple scheduling rule of servers moving at unit speed with decisions made independently of the released input (in contrast to the literature that uses the combinations of speed modulating, waiting, and decisions made with dependence to the released input) is enough to match the existing state-of-the-art competitive ratio. For $4$-Line-TRP, we have designed an improved algorithm restricting the release times to integers. For $k$-Line-DARP, our algorithm is the first to have the competitive ratio that improves with the increasing number of servers.   Our algorithms do not use request weights in their scheduling decisions. Their competitive guarantees follow from a per-request completion-time bound and the per-request lower bound. This makes the results robust to arbitrary weight distributions.   

Some important questions remain open. 

\vspace{2mm}
\noindent{\bf Lower Bounds.} For TRP with a fixed finite $k$, there is still  a considerable gap between the current lower bound $1+\frac{1}{2k-1}$ \cite{fink2009new} and the upper bounds (including ours). Therefore, it is an open question whether the lower bounds could be improved for TRP. Establishing improved lower bounds is also an interesting direction in the context of DARP. 

\vspace{2mm}
\noindent{\bf Weight-aware Algorithms.} All our algorithms have the same guarantee for weighted and unweighted objectives. A weight-aware algorithm could prioritize requests with large weights. It is an open question whether this can improve the competitive ratios without sacrificing robustness to arbitrary weights. Additionally, we used request-wise competitive analysis. It is an open question whether the competitive ratios could be improved doing instance-wise competitive analysis.

\vspace{2mm}
\noindent{\bf DARP.} Same-side return requests determine the current guarantee for $k$-Line-U-DARP. Same-side outward and cross-side requests have the better bound \(2q+1\), whereas return requests have bound \(4q-1\). Improving the return-request scheduling rule is therefore the most direct way to improve the bound in Theorem \ref{theorem:k-Line-U-DARP}. Moreover, it would be interesting to establish bounds for the capacitated variants of $k$-Line-DARP.  Finally, it would be interesting to design scalable algorithms for DARP in the arbitrary metric, going beyond the line metric case we studied in this paper. 

\vspace{4mm}
\noindent{\bf AI Statement.} The authors used AI to improve content, make proofs accessible, and correct grammar. The authors take full responsibility on the vaidity and correctness of the claimed results.

\bibliographystyle{plainurl}
\bibliography{references}

\end{document}